\pdfoutput=1
\documentclass[11pt,a4paper]{article}
\usepackage[utf8]{inputenc}
\usepackage[T1]{fontenc}
\usepackage[margin=2.5cm]{geometry}
\usepackage{amsmath,amssymb,mathtools}
\IfFileExists{newtxtext.sty}{\usepackage{newtxtext,newtxmath}}{\usepackage{mathptmx}} 
\usepackage{microtype}
\usepackage{graphicx}
\usepackage{xcolor}
\usepackage{authblk}
\usepackage{threeparttable}
\usepackage{float}
\usepackage[font=small,labelfont=bf,tableposition=top]{caption}
\usepackage[numbers,sort&compress]{natbib}
\usepackage[colorlinks,allcolors=blue!55!black]{hyperref}

\graphicspath{{figures/}}

\title{\bfseries GPU-parallel flicker spectroscopy of red blood cell populations}
\author[1,2]{Jorge Barcenilla Gonz\'alez}
\author[1]{Sandra Montalvo-Quir\'os}
\author[1,3]{Claudia Varela-Guisasola}
\author[1]{Carlos del Pozo-Rojas}
\author[2]{Lorena \'Alvarez P\'erez}
\author[2]{Jose M. S\'anchez Vel\'azquez}
\author[4]{Fernando D\'iaz de Mar\'ia}
\author[5,6,*]{Francisco Monroy}
\author[1,6,*]{Diego Herr\'aez-Aguilar}
\affil[1]{Instituto de Investigaciones Biosanitarias, Universidad Francisco de Vitoria, Pozuelo de Alarc\'on, Madrid, Spain}
\affil[2]{CEIEC, Universidad Francisco de Vitoria, Pozuelo de Alarc\'on, Madrid, Spain}
\affil[3]{Servicio de Farmacia, Hospital Universitario Ni\~no Jes\'us, Madrid, Spain}
\affil[4]{Department of Signal Theory and Communications, Universidad Carlos III de Madrid, Legan\'es, Madrid, Spain}
\affil[5]{Departamento de Qu\'imica F\'isica, Universidad Complutense de Madrid, Madrid, Spain}
\affil[6]{Translational Biophysics, Instituto de Investigaci\'on Sanitaria Hospital 12 de Octubre (imas12), Madrid, Spain}
\affil[*]{Correspondence: monroy@ucm.es, diego.herraez@ufv.es}
\date{}

\begin{document}
\maketitle

\begin{abstract}
\noindent The spontaneous membrane fluctuations of red blood cells (RBCs), known as flickering, provide access to membrane mechanics within Helfrich's curvature-elasticity framework. However, contour-based flicker spectroscopy has remained predominantly a single-cell technique, limiting its applicability to population-scale studies. 
Here, we introduce GPU-parallel flicker spectroscopy to interrogate simultaneously all eligible RBCs within a conventional brightfield recording. Combining deep-learning-based cell selection with GPU-batched sub-pixel contour tracking and motion correction, the method preserves the spatial, temporal and modal structure of individual membrane fluctuations. Increasing the number of tracked cells from one to seven increases the tracking time by only 11\%. An instrument-corrected, confined Helfrich model yields cell-resolved estimates of effective bending rigidity, tension and cytoskeletal confinement, complemented by spatially resolved descriptors of membrane dynamics. This multiscale representation transforms conventional videomicroscopy into mechanical maps of cell populations. We demonstrate the method on 4,729 RBCs from six healthy donors, resolving donor-dependent mechanical heterogeneity and detecting the response to a controlled membrane perturbation by quercetin. By extending Helfrich-based membrane fluctuation spectroscopy to the population scale, this technology 
provides a framework for fluctuation-based mechano-cytometry.
\end{abstract}

\renewcommand{\abstractname}{Significance}
\begin{abstract}
\noindent The spontaneous fluctuations of living membranes reveal their 
mechanical properties, a physical principle rooted in Wolfgang 
Helfrich's theory of membrane elasticity. Until now, contour-based 
flicker spectroscopy has largely explored this physics one cell 
at a time. By observing the fluctuations of multiple red blood 
cells simultaneously, we turn conventional microscopy into a 
tool for mapping cellular mechanics across entire populations. 
This approach introduces fluctuation-based mechano-cytometry, 
opening new avenues for exploring mechanical diversity and 
cellular responses to perturbations without imposing external 
deformation.
\end{abstract}

\section*{Introduction}

In his seminal 1973 paper, Wolfgang Helfrich established curvature 
elasticity as a constitutive principle of fluid lipid membranes, 
expressing their elastic energy in terms of mean and Gaussian 
curvatures, spontaneous curvature and bending moduli 
\cite{Helfrich1973}. This framework accounts for the characteristic 
biconcave shape of red blood cells (RBCs) \cite{Deuling1976-ep} 
and the emergence of entropic interactions between fluctuating 
membranes \cite{Helfrich1978}. Extensions of Helfrich's theory 
account for the renormalization of membrane elasticity by 
internal degrees of freedom \cite{Terzi2017,Pinigin2020} and 
curvature--composition coupling \cite{Hossein2024}. The Helfrich 
spectrum of thermal undulations reflects the interplay between 
bending rigidity and lateral tension, providing the physical 
basis for flicker spectroscopy \cite{Pecreaux2004}, whereby 
membrane mechanics is inferred from spontaneous shape fluctuations 
recorded by optical microscopy \cite{Rautu2017,Faizi2020}. Beyond 
static elasticity, fluctuation dynamics reveals anomalous bending 
relaxation \cite{Arriaga2009,RodriguezGarcia2011}, curvature--dilation 
coupling \cite{RodriguezGarcia2009,Mell2015} and intramembrane 
viscous dissipation \cite{Faizi2024}. More than five decades 
after Helfrich's seminal contribution, membrane fluctuations 
have thus become a quantitative probe of membrane mechanics 
and dynamics.

RBCs provide a paradigmatic realization of this physics in 
living matter. Their fluid lipid bilayer is mechanically coupled 
to an elastic spectrin--actin network \cite{Mohandas2008-ts}. 
The molecular architecture of this network \cite{Li2023-bm} 
is central to the composite mechanics of the cell envelope 
\cite{peng2013}. Since the pioneering analysis of erythrocyte 
flickering by Brochard and Lennon \cite{Brochard1975}, eigenmode 
decomposition \cite{Strey1995} and equatorial contour spectroscopy 
\cite{yoon2009} have enabled the inference of effective bending 
rigidity and membrane tension. Cytoskeletal confinement 
introduces an additional mechanical parameter accounting for 
the suppression of long-wavelength fluctuations \cite{Gov2003}. 
Flickering is sensitive to oxygenation and hydration 
\cite{yoon2009}, cell morphology \cite{Park2010shape} and active 
cytoskeletal forces \cite{Rodriguez-Garcia2015-ul}. This sensitivity 
has been exploited to probe membrane remodeling by biosurfactants 
\cite{Moleiro2025} and flavonoids \cite{pozo-rojas2026}. Flickering 
also reveals the mechanical consequences of metabolic defects 
\cite{Hernando-Ospina2025-mm} and the local membrane response 
to optical forces \cite{caselli2024}.

In living RBCs, thermal membrane fluctuations coexist with 
ATP-driven cytoskeletal activity \cite{betz2009,Park2010}. 
This active contribution leads to violations of the equilibrium 
fluctuation--dissipation relation \cite{turlier2016b} and 
sustains measurable energy dissipation \cite{diterlizzi2024}, 
associated with fluctuating cytoskeletal forces 
\cite{Dorn2026-ju}. Under these non-equilibrium conditions, 
the Helfrich spectrum serves as an effective mechanical reference. 
The inferred parameters reflect the combined effects of membrane 
elasticity, cytoskeletal coupling, cellular geometry, hydrodynamics 
and metabolic activity. Contour flicker spectroscopy exploits 
these spontaneous fluctuations as a mechanical probe, preserving 
the spatial, temporal and modal information encoded in the 
contour trajectory $r(\theta,t)$. Unlike ektacytometry 
\cite{Krishnevskaya2023-di} and microfluidic deformability 
cytometry \cite{Chen2022-kr,otto2015}, flicker spectroscopy 
requires no externally imposed deformation. It also complements 
force-based single-cell measurements by atomic force microscopy 
\cite{Barns2017-hl} and optical tweezers 
\cite{Gironella-Torrent2024,Dorn2026-ju}. Extending this label-free 
approach to the population scale would complement existing 
mechanical phenotyping technologies \cite{Kumari2024} while 
preserving the spontaneous fluctuation dynamics of individual 
cells.

Gradient-based contour segmentation enabled sub-pixel membrane 
localization \cite{usenik2011}, while GPU acceleration substantially 
increased the processing speed of individual contour trajectories 
\cite{mell2018}. Automated microscopy has recently extended RBC 
flicker spectroscopy to thousands of cells through sequential 
single-cell acquisition \cite{ayazi2026}. Beyond RBCs, population-scale 
fluctuation spectroscopy has revealed the mechanical diversity 
of biomolecular condensates \cite{Law2023}, with automated 
platforms such as FlickerPrint facilitating their large-scale 
mechanical characterization \cite{Williamson2025}. However, 
the simultaneous membrane fluctuations of multiple RBCs within 
a single microscopy recording remain largely unexploited.

Here, we introduce GPU-parallel flicker spectroscopy to interrogate 
simultaneously all eligible RBCs within a conventional brightfield 
recording. Automated morphological selection and GPU-batched contour 
tracking preserve individual fluctuation trajectories. Increasing 
the number of tracked cells from one to seven increases the 
tracking time by only 11\%. This approach enables multiscale 
mechanical mapping, from contour-resolved fluctuation dynamics 
to cell-resolved effective Helfrich parameters and their 
population distributions. We demonstrate its capabilities by 
resolving mechanical heterogeneity across six healthy donors 
and detecting the response to a controlled membrane perturbation 
by quercetin. By extending Helfrich-based fluctuation spectroscopy 
from individual membranes to cell populations, our method 
provides a technological foundation for 
\emph{fluctuation-based mechano-cytometry}.

\section*{Materials and Methods}

\subsection*{Ethics statement and blood collection}

The study was conducted in accordance with the Declaration of Helsinki and approved by the Research Ethics Committee of Universidad Francisco de Vitoria (approval reference 60/2024). Fresh capillary blood was obtained by finger prick from six healthy adult donors under a minimal-risk protocol, after written informed consent. Samples were processed using coded identifiers, and no identifiable personal data were collected or stored. Samples from each donor were processed independently.

\subsection*{RBC preparation and quercetin exposure}
PBS+ medium was prepared from 1$\times$ PBS (pH 7.4) supplemented with D-glucose (1.8 mg/mL) and bovine serum albumin (1.0 mg/mL), filtered through a 0.22~$\mu$m membrane and stored at 4~$^{\circ}$C until use. Whole blood was diluted 1:10 in PBS+, centrifuged at $5000\times g$ for 10~min at 4~$^{\circ}$C, and the erythrocyte pellet was gently resuspended in PBS+. This wash was performed twice, after which each suspension was adjusted to a final volume of 500~$\mu$L and kept at 37~$^{\circ}$C. All samples were measured within 3~h of preparation \cite{pozo-rojas2026}.

Quercetin ($\geq$95\% purity; CAS 117-39-5; Merck Life Science S.L.U., Madrid, Spain) was dissolved in 100\% DMSO to obtain a concentrated stock solution, which was prepared fresh on the day of each experiment and handled under light-protected conditions. The stock was diluted stepwise, first in DMSO and then in PBS+, to prevent precipitation of the flavonoid and to keep the DMSO content low, reaching a final quercetin concentration of 15~$\mu$g/mL ($\approx$50~$\mu$M) with a final DMSO content of 0.1\% (v/v). The control medium contained the same vehicle (PBS+ with 0.1\% (v/v) DMSO) \cite{pozo-rojas2026}.
The same washing protocol was applied to all samples and conditions. Because centrifugal washing can transiently perturb RBC shape and flickering \cite{pozo-rojas2026}, the washed cells were first allowed to recover for 1~h in PBS+ at 37~$^{\circ}$C. They were then incubated for a further 1~h at 37~$^{\circ}$C either with quercetin or with the vehicle alone (control), so that treated and control cells shared the same handling, the same vehicle and the same total time after preparation (2~h), and differed only in the presence of quercetin. The quercetin concentration was chosen in preliminary morphometric assays: quercetin crystallised at 45~$\mu$g/mL and produced no appreciable morphological change at 2.5~$\mu$g/mL. Preparations in which quercetin precipitated were discarded. All data reported in this work correspond to treated and control cells imaged at the end of this 2-h protocol.

\subsection*{Brightfield videomicroscopy}

For each acquisition, a 40~$\mu$L aliquot of the suspension was diluted in PBS+ at a 2:15 ratio and introduced into an 8-well chamber slide or onto a microscope slide. Cells settled by gravity, without deliberate adhesion or imposed flow. Videos were acquired at 37~$^{\circ}$C on a Leica THUNDER inverted microscope (Leica Microsystems GmbH/CMS GmbH, Wetzlar, Germany) equipped with a Leica K5 camera and an HC PL APO 100$\times$ oil-immersion objective. The pixel size was 0.065~$\mu$m, the frame interval 36~ms (27.8 frames/s) and the exposure time 10~ms. Each recording comprised 1000 frames of $2048\times2048$ pixels and was stored as an uncompressed 16-bit Leica LIF file. Several fields of view (typically 6--8) were recorded per sample. The optical configuration and acquisition settings were identical for all donors and conditions.

\subsection*{Overview of the workflow}

\begin{figure}[tbp]
\centering
\includegraphics[width=0.9\linewidth]{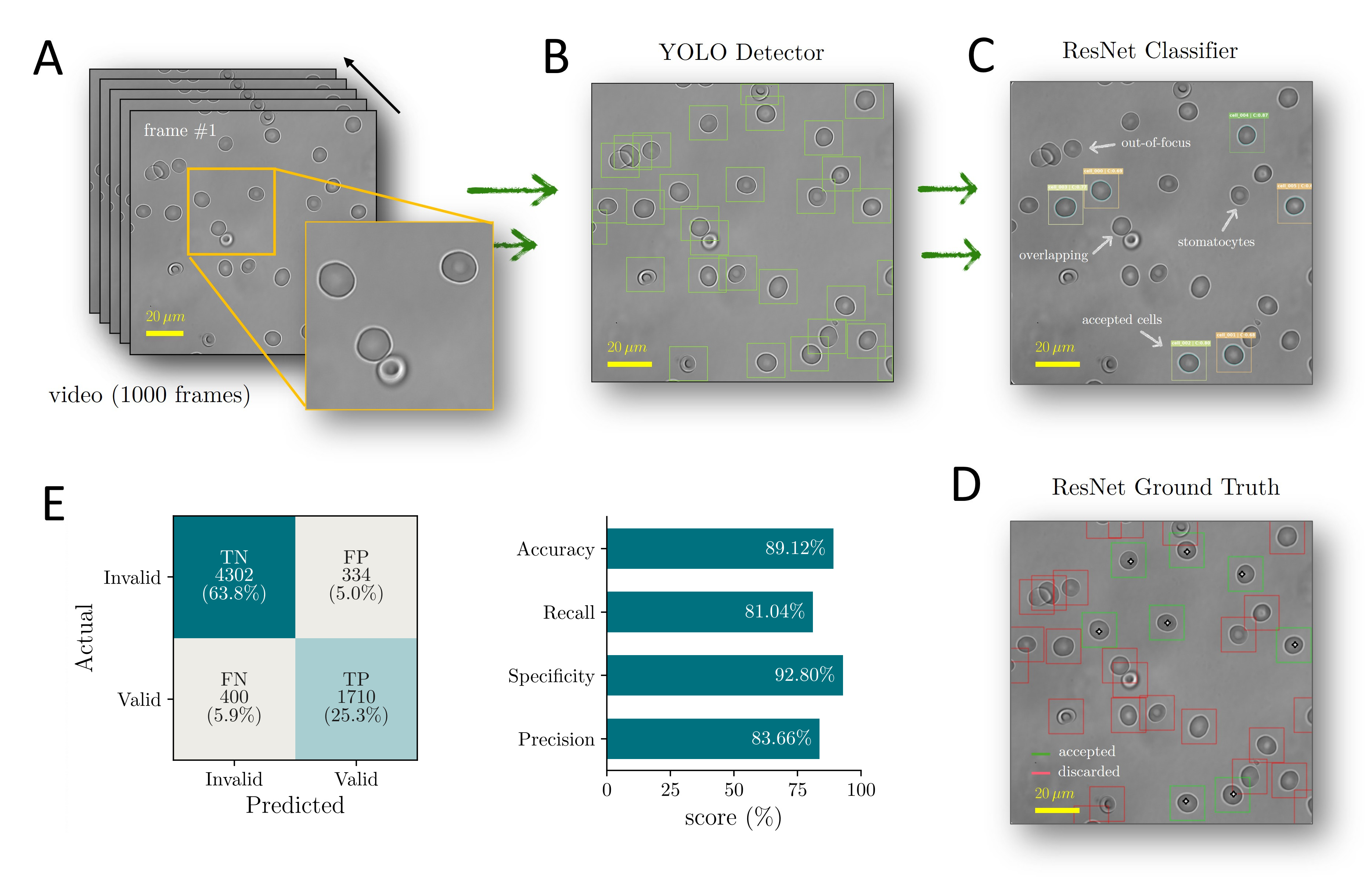}
\caption{\textbf{Two-stage automated eligibility gate for contour fluctuation analysis.} (\textbf{A}) A 1000-frame brightfield video provides the multicellular input; the inset highlights the morphological diversity within a field of view. (\textbf{B}) The YOLOv8n detector localizes cell-like candidates on the first frame, maximizing sensitivity before quality control. (\textbf{C}) The ResNet18 classifier assigns a morphological eligibility score to every candidate and retains isolated, normocytic discocytes (labelled boxes, with their classifier confidence), while overlapping, out-of-focus and non-discocytic objects, such as stomatocytes, are rejected (arrows). (\textbf{D}) Expert reference labels for the same field (green, accepted; red, discarded), used to construct and evaluate the eligibility dataset. (\textbf{E}) Agreement between the classifier and the expert labels over the 6,746 regions of interest of the annotated dataset at the conventional threshold $P=0.5$: confusion matrix (left) and accuracy, sensitivity, specificity and precision (right). The production threshold is $P=0.2$ (Fig.~S1). Scale bars, 20~$\mu$m.}
\label{fig:gate}
\end{figure}

\begin{figure}[tbp]
\centering
\includegraphics[width=0.4\linewidth]{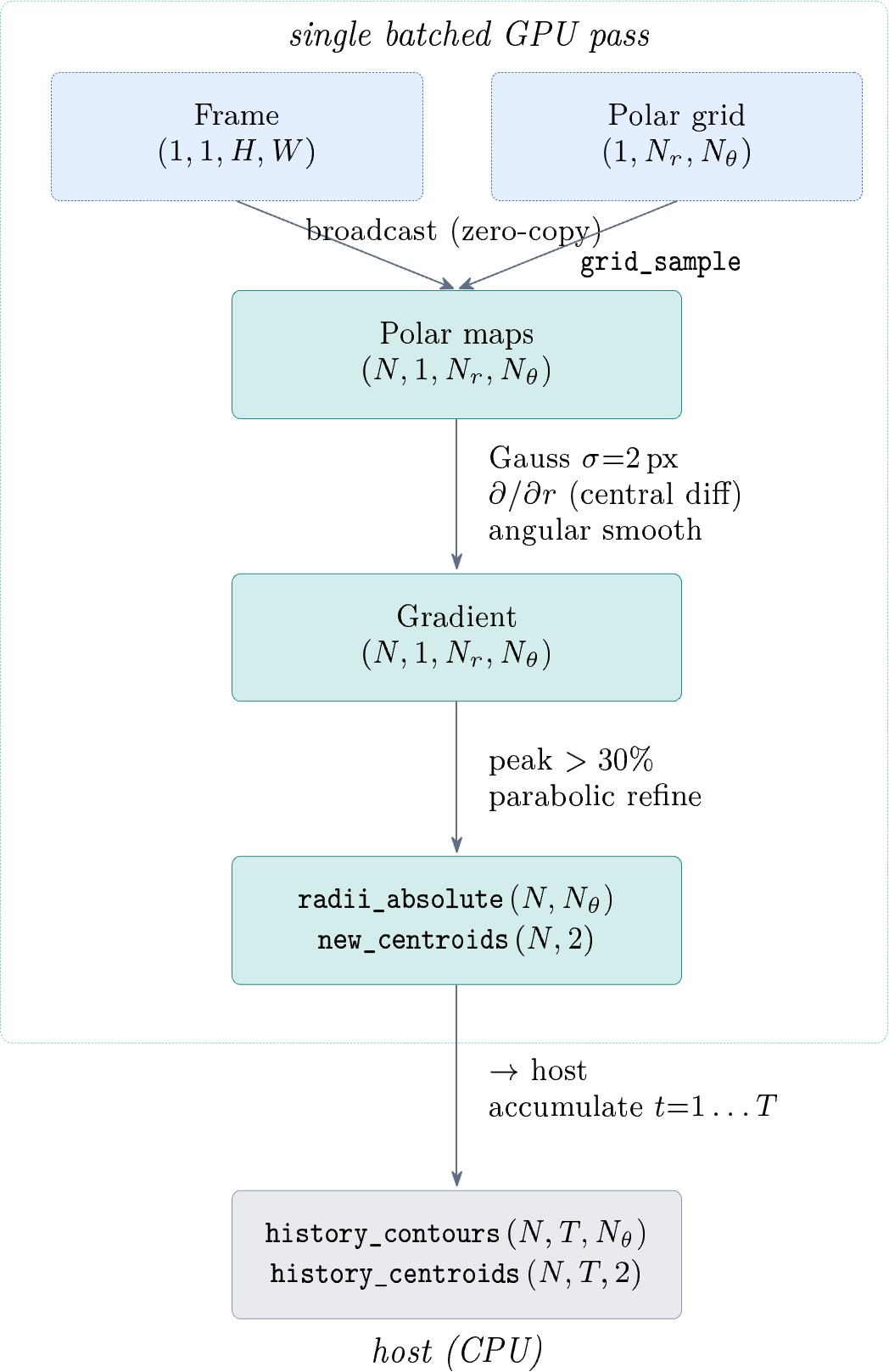}
\caption{\textbf{GPU-batched polar contour tracking.} Data flow of one frame. The frame is broadcast to the polar sampling grids of the $N$ accepted cells, so that the cell index becomes the batch dimension of the polar maps and of the gradient tensors. Radial smoothing, differentiation, angular smoothing, peak detection and parabolic sub-pixel refinement are performed in a single GPU pass, yielding the contour radii and updated centroids of all cells, which are accumulated on the host over the $T$ frames of the recording.}
\label{fig:batch}
\end{figure}

\begin{figure}[tbp]
\centering
\includegraphics[width=\linewidth]{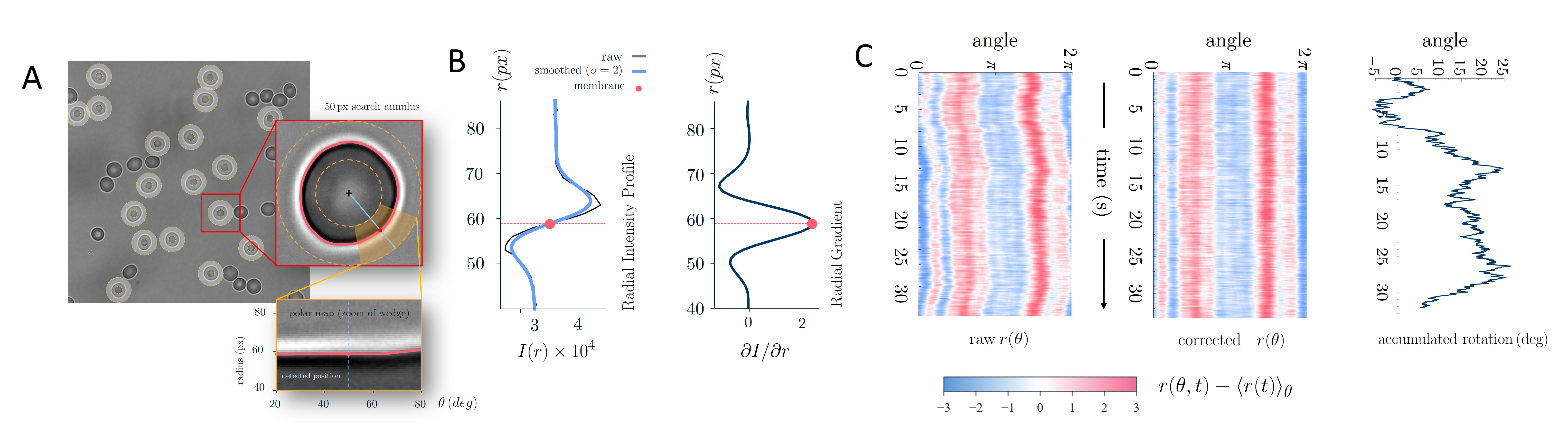}
\caption{\textbf{Sub-pixel contour extraction and motion correction.} (\textbf{A}) Field of view with the accepted cells and polar sampling of one cell over a 50-pixel search annulus; the lower inset shows the polar map of the highlighted wedge with the detected membrane position. (\textbf{B}) Representative radial intensity profile, raw and smoothed (Gaussian width 2 pixels), and its radial gradient; the membrane is localized at the positive gradient peak (dot) and refined to sub-pixel precision. (\textbf{C}) Contour kymographs before (raw) and after (corrected) rotational alignment, shown as $r(\theta,t)-\langle r(t)\rangle_\theta$, and accumulated rotation removed by the correction over the recording.}
\label{fig:contour}
\end{figure}

The workflow converts each brightfield video into contour trajectories, fluctuation observables and effective mechanical parameters for every eligible cell of the field. It comprises four stages: 1) a two-stage eligibility gate that first detects cell-like objects and then selects isolated discocytes suitable for contour analysis (Fig.~\ref{fig:gate}); 2) batched sub-pixel contour extraction, in which all accepted cells of a frame are processed in a single GPU pass (Figs.~\ref{fig:batch} and \ref{fig:contour}); 3) translational and rotational motion correction; and 4) extraction of fluctuation observables and inference of effective Helfrich parameters for each cell. Detection and selection are performed only on the first frame of each video, since the accepted cells are then tracked throughout the recording; the remaining stages operate on the complete recording.

\subsection*{Candidate detection}

Cell-like objects were localized in the first frame of each video with the YOLOv8n architecture \cite{Redmon2016-kt}, as implemented in Ultralytics YOLOv8 \cite{Jocher2023-yolov8}, fine-tuned on the BCCD blood-smear dataset with cell masks \cite{Lahiri2023-bccd} (1,169 training and 159 validation images, converted to bounding boxes of a single class) for 20 epochs with the AdamW optimizer \cite{Loshchilov2019-adamw} (initial learning rate $10^{-3}$) at an input resolution of $640\times640$ pixels, to which the $2048\times2048$-pixel frames were also rescaled for detection. The detector was not retrained on images from this study; its behaviour on them is illustrated in Fig.~S3, and its output is filtered by the classifier described below, which was trained on images from this study. Each detection returned a bounding box, whose centre $(c_x,c_y)$ initialized the extraction of a region of interest and the contour tracking. Detection was deliberately designed to maximize sensitivity: unsuitable candidates, such as overlapping or defocused cells, non-discocytic morphologies and debris, are detected alongside isolated discocytes (Fig.~S3), and the selection of candidates for contour analysis is delegated to the morphological classifier described below.

\subsection*{Morphological eligibility classifier}

Each detection was subsequently evaluated by an ImageNet-pretrained \cite{Deng2009-imagenet} ResNet18 classifier \cite{he2016deep} trained to determine morphological eligibility. The classifier does not assign a diagnostic phenotype; it distinguishes normocytic, discocyte-like cells suitable for contour fluctuation analysis from candidates for which reliable contour tracking is not expected. For each detection, a square region of interest of side $2D_{\mathrm{RBC}}$, where $D_{\mathrm{RBC}}$ denotes the nominal cell diameter, was extracted around the detected centroid (approximately $256\times256$ pixels under the present imaging conditions).

The annotated dataset comprised 6,746 regions of interest labelled by an expert on the first frame of each video: 2,110 eligible discocyte-like cells and 4,636 candidates not marked as eligible, the latter including overlapping cells, strongly defocused objects, crenated or otherwise markedly non-discocytic cells, debris, and cells with insufficient contour symmetry or boundary sharpness. The final fully connected layer of ResNet18 was replaced by a fully connected layer with two outputs, all layers were fine-tuned, and class imbalance was compensated with a cross-entropy loss weighted by inverse class frequencies. The classifier was trained on this dataset, with a fraction of the regions held out for model selection. Candidates with a classifier output $P>0.2$ were accepted for contour analysis; the training details and the choice of this threshold are given in Section~S1 of the Supporting Material.

\subsection*{Batched sub-pixel contour extraction}

Each eligible discocyte was represented in a polar coordinate system centred on its estimated centroid (Fig.~\ref{fig:contour}A). Following previous contour flicker methods \cite{usenik2011,mell2018,yoon2009}, the normalized brightfield image was sampled at $N_\theta=1024$ uniformly spaced angles over a radial annulus spanning the expected membrane position (50 pixels wide), using bicubic interpolation. This transformation converts the localization of the membrane into a one-dimensional edge-detection problem along each angular ray. For every ray, the radial intensity profile was smoothed with a Gaussian filter (standard deviation 2 pixels) and differentiated with a central-difference stencil. The membrane was located at the innermost positive gradient peak exceeding 30\% of the maximum positive gradient along that ray, which corresponds to the transition from the darker cell interior to the brighter background while rejecting secondary edges and out-of-focus structures (Fig.~\ref{fig:contour}B). The gradient map was smoothed along the angular coordinate with a Gaussian filter ($\sigma_\theta=0.026$~rad), and the discrete peak position was refined by parabolic interpolation to yield the sub-pixel contour radius $r(\theta,t)$.

The defining feature of the implementation is that all accepted cells of a frame are processed together (Fig.~\ref{fig:batch}). The frame is broadcast to the polar sampling grids of the $N$ accepted cells, so that the cell index becomes the batch dimension of a tensor of shape $(N,1,N_r,N_\theta)$, with $N_r$ the number of radial samples. Interpolation, radial smoothing, differentiation, angular smoothing, peak detection and sub-pixel refinement are then executed as tensor operations in a single GPU pass, implemented in PyTorch \cite{Paszke2019-pytorch}, without an explicit loop over cells. After contour extraction, the geometric centroid of each contour was computed and used as the centre of the polar grid in the next frame. This frame-by-frame update compensates for slow translational motion. Contour radii and centroids of all cells were transferred from the GPU to CPU memory and accumulated over the complete recording, yielding arrays of shape $(N,T,N_\theta)$ and $(N,T,2)$, with $T$ the number of frames.

The contour-localization precision, estimated from the zero-lag intercept of the transverse mean-square displacement of the contour (Section~S3), had a median of $\sigma_{\mathrm{loc}}=14.5$~nm (interquartile range 13.6--15.5~nm; 0.22 pixels) over the cells of the quercetin experiment. Because membrane motion that decorrelates within one frame interval also contributes to this intercept, this value is an upper bound of the localization error.

\subsection*{Motion correction}

Translational motion was compensated for by expressing each contour relative to its geometric centre, updated at each frame. Residual rotational motion was then corrected by circularly aligning each contour with an adaptive reference profile (Fig.~\ref{fig:contour}C). For each frame, the angular shift that maximized the circular cross-correlation between the current contour and the reference profile was estimated in the Fourier domain and applied as a cyclic shift. The frame-to-frame variation in the angular shift was limited to $\pm2$ angular bins to prevent abrupt changes in alignment. The reference was initialized with the first re-centred contour and updated after each alignment by exponential averaging, using a weighting factor of 0.05, which lets it follow gradual shape changes without absorbing the short-timescale fluctuations. Unless stated otherwise, $r(\theta,t)$ denotes the translation- and rotation-corrected contour radius.

\subsection*{Fluctuation observables}

\begin{figure}[tbp]
\centering
\includegraphics[width=\linewidth]{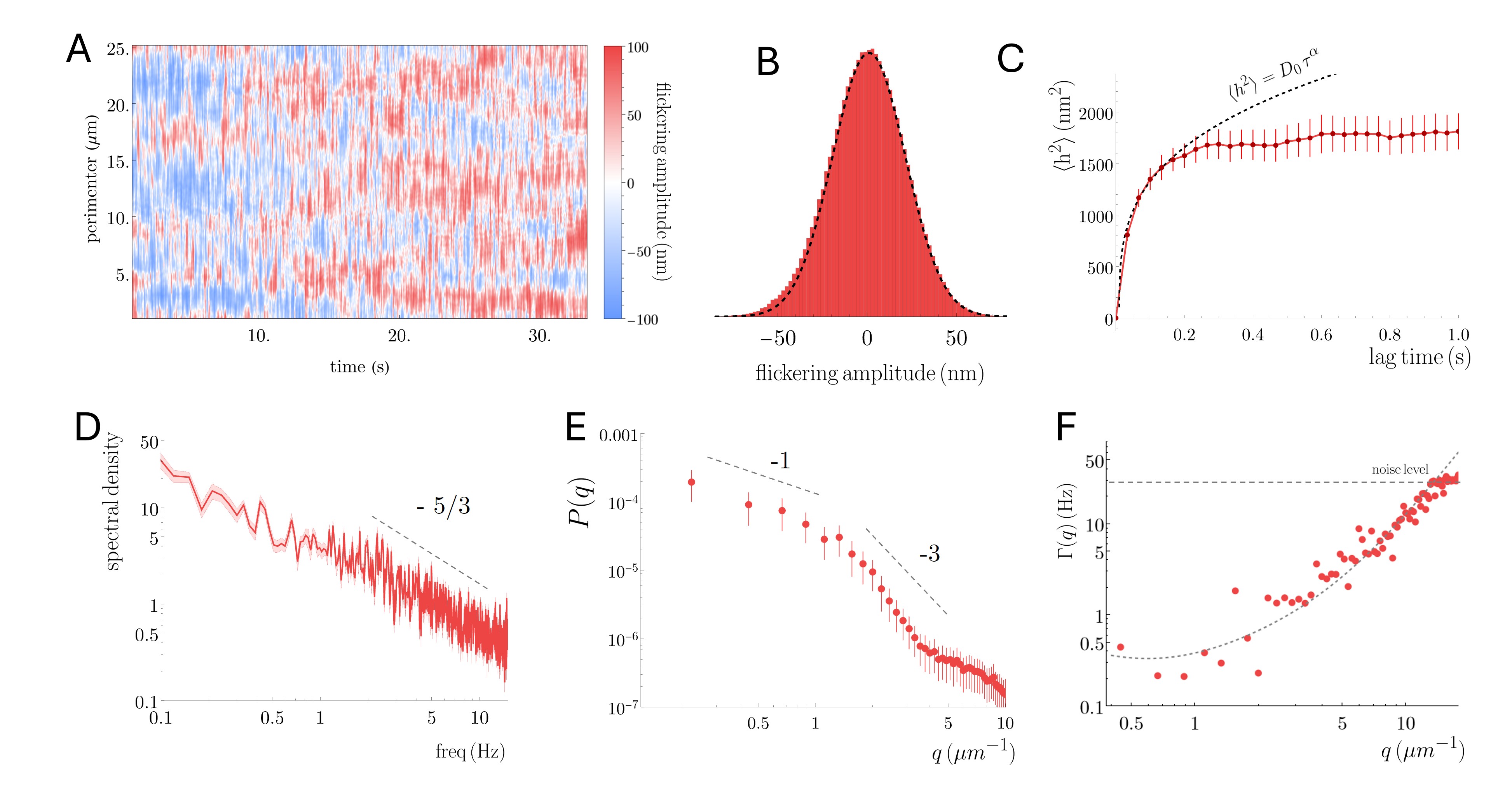}
\caption{\textbf{Single-cell contour fluctuation observables of a representative erythrocyte.} (\textbf{A}) Corrected space--time fluctuation map, $u(\theta,t)$, along the cell perimeter. (\textbf{B}) Distribution of radial displacements; dashed line, Gaussian fit. (\textbf{C}) Transverse mean-square displacement, showing short-lag growth followed by a plateau; dashed line, $\langle h^2\rangle=D_0\tau^{\alpha}$ fitted at short lags. (\textbf{D}) Temporal power spectral density, with an approximate $f^{-5/3}$ decay (dashed guide). (\textbf{E}) Static angular spectrum $P(n)$; dashed guides indicate the $q^{-1}$ and $q^{-3}$ scaling expected for the projected contour spectrum in the tension- and bending-dominated regimes, respectively. The measured decay is steeper because of the instrumental attenuation of high modes, which is included in the fitted model (Eq.~\ref{eq:helfrich_model}; Section~S4). (\textbf{F}) Mode-resolved relaxation rates $\Gamma(q)$ calculated from the modal autocorrelation functions; dotted line, confined Helfrich dispersion relation (Eq.~\ref{eq:relaxation}); horizontal dashed line, estimated noise level. In E and F, each mode $n$ is plotted at its wavenumber along the contour, $q_n=n/R$.}
\label{fig:single}
\end{figure}

\begin{figure}[tbp]
\centering
\includegraphics[width=0.95\linewidth]{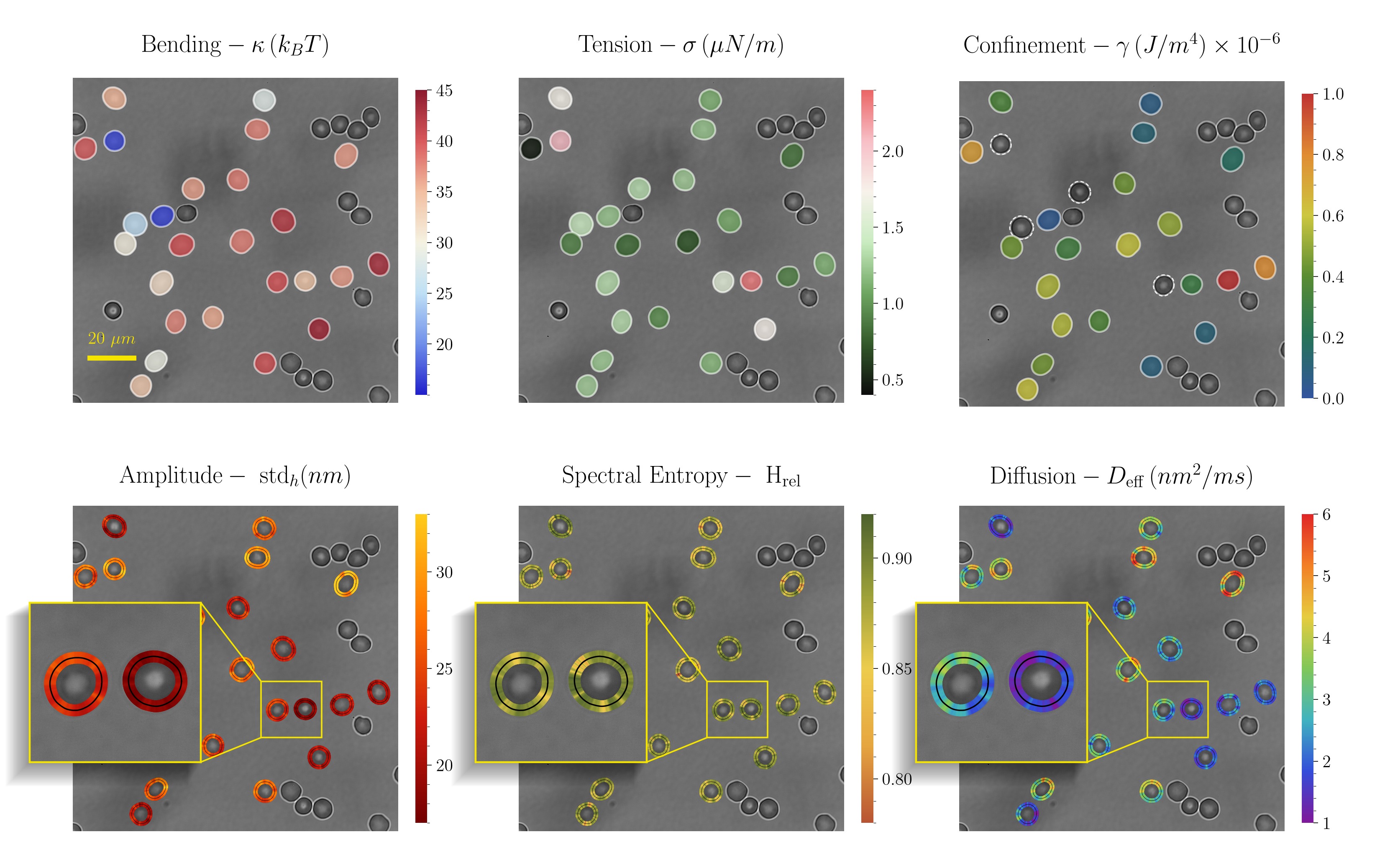}
\caption{\textbf{Multiscale mechanical mapping of RBCs within a single brightfield field of view.} The field shows RBCs exposed to quercetin (15~$\mu$g/mL) during the second hour. \emph{Top row}: cell-resolved effective Helfrich parameters. Each accepted discocyte is colour-coded according to its effective bending rigidity, $\kappa$, tension, $\sigma$, or confinement, $\gamma$, inferred by fitting its angular fluctuation spectrum to the confined Helfrich model (Eq.~\ref{eq:helfrich_model}). In the $\gamma$ panel, a dashed outline marks the cells whose $\gamma$ is at the lower bound of the fit. \emph{Bottom row}: contour-resolved dynamical descriptors. The local fluctuation amplitude, $s_h$, relative spectral entropy, $H_{\mathrm{rel}}$, and short-lag effective diffusion coefficient, $D_{\mathrm{eff}}$, were calculated independently at every angular position of each contour and projected back onto the membrane. Insets magnify two neighbouring cells to illustrate intracellular heterogeneity. Cells without a coloured overlay did not meet the morphological or contour-analysis quality-control criteria. Scale bar, 20~$\mu$m.}
\label{fig:maps}
\end{figure}

For each cell, the time-averaged contour and the radial fluctuation field were defined as
\begin{equation}
\bar r(\theta)=\frac{1}{T}\sum_{t=1}^{T}r(\theta,t),
\qquad
u(\theta,t)=r(\theta,t)-\bar r(\theta),
\label{eq:u}
\end{equation}
after conversion from pixels to micrometres. This representation removes the static shape of each cell while preserving the perimeter-resolved membrane displacements (the displacement $u$ is labelled $h$ in Figs.~\ref{fig:single} and \ref{fig:maps}). The local fluctuation amplitude was quantified as the temporal standard deviation $s_h(\theta)=\langle u(\theta,t)^2\rangle_t^{1/2}$, and summarized for each cell by its angular mean. The transverse mean-square displacement (MSD),
\begin{equation}
\mathrm{MSD}(\theta,\tau)=\left\langle\left[u(\theta,t+\tau)-u(\theta,t)\right]^2\right\rangle_t,
\label{eq:msd}
\end{equation}
was calculated for lags up to $T/4$. A short-lag effective diffusion coefficient, $D_{\mathrm{eff}}$, and an anomalous exponent, $\alpha_{\mathrm{anom}}$, were obtained from the MSD over the first 10 lags ($\tau\le0.36$~s) \cite{Hernando-Ospina2025-mm,caselli2024}, the latter from the slope of $\log\mathrm{MSD}$ versus $\log\tau$. These are descriptive parameters of contour dynamics: $\alpha_{\mathrm{anom}}=1$ corresponds to diffusive scaling and $\alpha_{\mathrm{anom}}<1$ to subdiffusive behaviour.

The temporal power spectral density, $S(\theta,f)$, was estimated at each angular position with Welch periodograms and Hann windows. After excluding the zero-frequency component, the normalized distribution $p_f(\theta)=S(\theta,f)/\sum_{f}S(\theta,f)$ was used to compute the relative spectral entropy,
\begin{equation}
H_{\mathrm{rel}}(\theta)=-\frac{1}{\log N_f}\sum_{f=f_{\min}}^{f_{\max}}p_f(\theta)\log p_f(\theta),
\label{eq:entropy}
\end{equation}
with $N_f$ the number of non-zero frequency bins. Values close to one indicate that fluctuation power is spread broadly across frequencies, and lower values that it is concentrated in a narrower band. The cell-level value of $H_{\mathrm{rel}}$ is the angular mean of $H_{\mathrm{rel}}(\theta)$.

The fluctuation field was decomposed into angular Fourier modes,
\begin{equation}
u_n(t)=\frac{1}{N_\theta}\sum_{j=0}^{N_\theta-1}u(\theta_j,t)\,e^{-in\theta_j},
\qquad
P(n)=\left\langle|u_n(t)|^2\right\rangle_t,
\label{eq:modes}
\end{equation}
where $P(n)$ is the static angular spectrum. No angular window was applied because the contour is periodic. Mode $n=0$ represents the mean radius and mode $n=1$ is dominated by residual translation, so both were excluded. All modal analyses used modes $n=2$--20; at higher mode numbers the signal approaches the localization noise floor under the present acquisition conditions. Each mode $n$ is associated with the wavenumber $q_n=n/R$ along the contour, with $R$ the area-equivalent radius of the cell.

\subsection*{Confined Helfrich model and inference of effective parameters}

Effective mechanical parameters were inferred from $P(n)$ with a confined Helfrich description of the membrane \cite{Helfrich1973,Gov2003,yoon2009,pozo-rojas2026}, in which a planar membrane mode of wavenumber $k$ has mean-square amplitude $k_{\mathrm{B}}T/[A(\kappa k^4+\sigma k^2+\gamma)]$, with $\kappa$ the effective bending rigidity, $\sigma$ the effective tension and $\gamma$ an effective confinement term associated with the cytoskeleton. Because only the equatorial contour is observed, each angular mode $n$ collects all planar modes with wavevector component $q_n$ along the contour and any component $q_y$ normal to it \cite{Pecreaux2004,yoon2009}. In addition, the measured spectrum is filtered by the camera exposure and by the angular smoothing applied during contour detection. Including both instrumental filters, the model of the measured spectrum is
\begin{equation}
P_{\mathrm{mod}}(n)=\frac{k_{\mathrm{B}}T}{\pi L}\,e^{-(n\sigma_\theta)^2}\int_0^\infty
\frac{f\!\left(\tau_e/\tau(k)\right)}{\kappa k^4+\sigma k^2+\gamma}\,dq_y,
\qquad k=\sqrt{q_n^2+q_y^2},
\label{eq:helfrich_model}
\end{equation}
where $L=2\pi R$ is the contour length and $f(x)=2(x-1+e^{-x})/x^2$ is the fraction of the variance of a mode with relaxation time $\tau(k)$ retained when it is averaged over the exposure time $\tau_e$ \cite{Pecreaux2004}. Slow modes ($\tau(k)\gg\tau_e$) are unaffected ($f\to1$), whereas fast modes ($\tau(k)\ll\tau_e$) are averaged out within a frame ($f\simeq2\tau(k)/\tau_e$). The relaxation time follows from the overdamped dynamics of a planar mode \cite{Brochard1975,Rodriguez-Garcia2015-ul},
\begin{equation}
\Gamma(k)=\frac{1}{\tau(k)}=\frac{\kappa k^4+\sigma k^2+\gamma}{4\bar{\eta}\,k},
\label{eq:relaxation}
\end{equation}
with $\bar\eta=(\eta_{\mathrm{in}}+\eta_{\mathrm{out}})/2$ the mean viscosity of the inner and outer fluids. The model was evaluated with $T=310$~K, $\tau_e=10$~ms, $\sigma_\theta=0.026$~rad and $\bar\eta=6$~mPa\,s \cite{Rodriguez-Garcia2015-ul,yoon2009}. In the ideal limit ($\tau_e\to0$, $\sigma_\theta=0$, $\gamma=0$), Eq.~\ref{eq:helfrich_model} reduces to the equatorial spectrum of Yoon \emph{et al.} \cite{yoon2009}, which decays as $q_n^{-1}$ where tension dominates and as $q_n^{-3}$ where bending dominates (Section~S4).

For each cell, $\kappa$, $\sigma$ and $\gamma$ were estimated jointly by minimizing the unweighted sum of squared logarithmic residuals, $\sum_{n=2}^{20}[\ln P_{\mathrm{mod}}(n)-\ln P(n)]^2$, with respect to $\ln\kappa$, $\ln\sigma$ and $\ln\gamma$ within fixed bounds (Section~S4). Logarithmic residuals weight all modes equally across the several decades spanned by $P(n)$. Estimates reaching a bound were flagged and kept at the bound value, and standard errors were obtained from the Jacobian of the fit. Hereafter, $\kappa$, $\sigma$ and $\gamma$ denote these effective parameters ($\kappa_{\mathrm{eff}}$, $\sigma_{\mathrm{eff}}$, $\gamma_{\mathrm{eff}}$). They are model-dependent descriptors of the measured contour fluctuations, conditioned on the assumed viscosity, and should not be interpreted as direct measurements of intrinsic material constants of the bilayer or the cytoskeleton.

\subsection*{Mode dynamics}

The temporal dynamics of each angular mode was characterized by its normalized autocorrelation function,
\begin{equation}
C_n(\tau)=\frac{\left|\left\langle u_n^{*}(t)\,u_n(t+\tau)\right\rangle_t\right|}{\left\langle|u_n(t)|^2\right\rangle_t}.
\label{eq:autocorr}
\end{equation}
For $n=2$--20, the half-decorrelation time $\tau_{n,1/2}$ was defined as the first lag at which $C_n(\tau)$ fell below 0.5, obtained by linear interpolation between frames, and the relaxation rate was calculated as $\Gamma(n)=\ln2/\tau_{n,1/2}$, which assumes exponential relaxation. Modes for which $C_n$ was already below 0.5 at the first lag relax faster than the frame interval and were treated as temporally unresolved. At the present frame interval only the lowest modes are temporally resolved, so the empirical dispersion relation was used as a qualitative consistency check of the static parameters (Eq.~\ref{eq:relaxation}), not for their estimation.

\subsection*{Computational benchmark}

The computational cost of the batched stage was measured on an NVIDIA GeForce RTX 4060 Laptop GPU, using 300-frame recordings at $N_\theta=1024$ and averaging over eight representative videos. The timed operations were polar resampling, gradient-based membrane localization, sub-pixel refinement, centroid re-centring and rotational correction. Video loading, YOLO detection, ResNet classification, Helfrich fitting and the computation of fluctuation observables were not included in the benchmark.

\subsection*{Statistical analysis}

Cell-level parameters were compared between control and quercetin-treated cells separately for each donor, using two-sided Mann--Whitney $U$ tests without correction for multiple comparisons. Cells with a parameter at a fit bound were excluded from the analysis of that parameter. Values are reported as mean $\pm$ standard error of the mean unless stated otherwise.

\section*{Results}

\subsection*{Automated eligibility gating defines the analysed population}

The quantitative interpretation of contour fluctuations requires a well-defined, quasi-circular equatorial contour. The first task of the workflow is therefore to decide, among all objects in a field of view, which cells are suitable for flicker spectroscopy. The two-stage gate separates the initial detection of cell-like objects from their subsequent selection based on more stringent morphological criteria (Fig.~\ref{fig:gate}). In a representative field, YOLOv8n detected isolated discocytes together with objects that were subsequently identified as overlapping, defocused or morphologically unsuitable, such as stomatocytes (Fig.~\ref{fig:gate}B--D).

Over the 6,746 expert-labelled regions of interest, at the conventional threshold $P=0.5$ the ResNet18 classifier reached an accuracy of 89.12\%, a sensitivity of 81.04\%, a specificity of 92.80\% and a precision of 83.66\% (Fig.~\ref{fig:gate}E; Table~S1). Since incorrectly rejecting an eligible cell results in its irreversible loss, whereas an accepted unsuitable candidate can still be discarded by the contour-level quality controls of the following stages, the production threshold was lowered to $P=0.2$, reducing the number of incorrectly rejected eligible cells from 400 to 148. Of the 730 candidates accepted at this threshold but not marked as eligible by the expert, 694 (95\%) were found to be usable when a second expert re-examined them with the kymographs and snapshots of their tracked contours (Fig.~S1; Section~S1). The criterion was different: the original labels were assigned from the first frame alone and are conservative, whereas the re-examination asked whether the tracked contour was usable. The candidates rejected by the classifier were not re-examined. These metrics characterize morphological selection, not the precision of the mechanical measurement. In the quercetin experiment, the classifier accepted between 33\% and 43\% of the YOLO candidates, depending on the donor (Table~\ref{tab:yolo}; Fig.~S2), for a total of 4,729 cells.

\begin{table}[hbt!]
\caption{Eligibility yield of the morphological classifier in the quercetin experiment. Detection and classification were performed on the first frame of each video; control and quercetin-treated cells are pooled. $N$ is the number of cells accepted by the classifier ($P>0.2$) for each donor.}
\label{tab:yolo}
\centering
\begin{threeparttable}
\begin{tabular}{ccc}
\hline
Donor & YOLO candidates accepted (\%) & $N$ \\
\hline
\#1 & 35 & 648 \\
\#2 & 43 & 1,089 \\
\#3 & 38 & 871 \\
\#4 & 41 & 780 \\
\#5 & 33 & 546 \\
\#6 & 36 & 795 \\
\hline
All donors & 38\tnote{a} & 4,729 \\
\hline
\end{tabular}
\begin{tablenotes}
\item[a] 4,729 of 12,411 YOLO detections; the unweighted mean of the per-donor rates is 37.8\%.
\end{tablenotes}
\end{threeparttable}
\end{table}

\subsection*{GPU-batched parallelization with limited marginal tracking cost over the tested cell range}

We next quantified how the cost of the batched stage depends on the number of cells accepted in a field of view (Table~\ref{tab:benchmark}). Processing a 300-frame recording required between 0.321~s for one cell and 0.358~s for seven cells, corresponding to tracking rates of 935 and 838 frames/s, respectively (896 frames/s on average). Over this range, the wall time increased by about 11\%, or approximately 6~ms per additional cell for the whole recording, whereas the number of cells, and therefore the amount of contour data produced, increased sevenfold. This behaviour reflects the batched design: polar resampling, membrane localization, centroid updating and rotational alignment are applied to all cells as tensor operations, so the cost of these operations is dominated by the number of frames and fields of view rather than by the number of cells in each field. The statement is restricted to the timed operations, to the tested range of one to seven accepted cells per field, and to the available GPU memory; denser fields were not evaluated.

\begin{table}[hbt!]
\caption{Computational cost of batched contour tracking and motion correction. Measurements used 300-frame recordings at $N_\theta=1024$, averaged over eight videos (NVIDIA GeForce RTX 4060 Laptop GPU). Timed operations: polar resampling, membrane localization, sub-pixel refinement, centroid re-centring and rotational correction.}
\label{tab:benchmark}
\centering
\begin{tabular}{ccc}
\hline
Cells per field & GPU wall time (s) & Processing rate (frames/s) \\
\hline
1 & $0.321 \pm 0.005$ & $935 \pm 15$ \\
2 & $0.327 \pm 0.005$ & $917 \pm 14$ \\
3 & $0.335 \pm 0.005$ & $896 \pm 13$ \\
4 & $0.329 \pm 0.005$ & $912 \pm 14$ \\
5 & $0.335 \pm 0.005$ & $896 \pm 13$ \\
6 & $0.341 \pm 0.005$ & $880 \pm 13$ \\
7 & $0.358 \pm 0.005$ & $838 \pm 12$ \\
\hline
Mean & $0.335 \pm 0.012$ & $896 \pm 31$ \\
\hline
\end{tabular}
\end{table}

These figures can be placed in the context of previous implementations, although they do not constitute a controlled comparison. The GPU contour tracker HiPFSTA was designed to localize a single contour with nanometric precision in long, high-speed recordings, and has been reported to process an 80,000-frame video of one cell in approximately 2.2~h \cite{mell2018}. The automated flickering pipeline of Ayazi \emph{et al.} tracks one cell per video at about 914 frames/s using all the cores of a desktop CPU \cite{ayazi2026}. The present workflow operates at a similar frame rate but tracks every eligible cell of the field concurrently; with seven cells per field, it processes about $6\times10^{3}$ cell-frames per second. The three implementations differ in recording length, frame rate, acquisition protocol, hardware and downstream processing, and the comparison illustrates differences in architecture (one cell versus all cells per recording) rather than relative speed.

\subsection*{Single-cell observables are consistent with established RBC flickering phenomenology}

Before analysing populations, we verified that parallel processing preserves the physical content of individual contour trajectories. Figure~\ref{fig:single} summarizes the observables extracted for a representative erythrocyte of the study cohort. We focus here on phenomenological consistency with published observations, as the inferred mechanical parameters are not independently validated in this work.

The corrected space--time fluctuation map revealed marked spatiotemporal heterogeneity (Fig.~\ref{fig:single}A). Fluctuations were not uniformly distributed along the perimeter but appeared as localized, transient regions of enhanced and reduced motion, as previously observed in RBCs with imaging- and force-based measurements \cite{diterlizzi2024,caselli2024}. The distribution of radial displacements was approximately Gaussian and centred at zero, as expected after subtraction of the mean contour, with displacements spanning roughly $\pm60$~nm (Fig.~\ref{fig:single}B). Across the population, the median per-cell fluctuation amplitude was 27~nm (interquartile range 24--30~nm), comparable to the 20--30~nm reported for healthy discocytes by high-speed contour flicker spectroscopy \cite{diterlizzi2024,caselli2024}.

The transverse MSD increased at short lags and approached a plateau beyond approximately 0.3~s (Fig.~\ref{fig:single}C), the signature of strongly subdiffusive, confined membrane motion. The temporal power spectral density decayed approximately as $f^{-5/3}$ over the resolved band (Fig.~\ref{fig:single}D), a broadband scaling previously reported for the flickering of RBC membranes in the corresponding frequency range \cite{caselli2024}. At 27.8 frames/s, the accessible band lies below about 14~Hz, so this scaling describes the slow fluctuations of the membrane and is not used here to discriminate thermal from active contributions.

The static angular spectrum $P(n)$ decreased over almost three decades across the analysed modes (Fig.~\ref{fig:single}E). For a contour projected from a fluctuating membrane, the ideal spectrum decays as $q_n^{-1}$ where tension dominates and as $q_n^{-3}$ where bending dominates (dashed guides in Fig.~\ref{fig:single}E; Section~S4). The measured spectrum is steeper than these ideal laws, because the camera exposure and the angular smoothing of the contour detection progressively attenuate the higher modes. Both instrumental filters are explicitly included in the model fitted to each cell (Eq.~\ref{eq:helfrich_model}); without them, the attenuation of the high modes would be misattributed to a stiffer membrane (Section~S4). At the highest wavenumbers, the spectrum flattens as it approaches the localization noise floor.

Finally, the mode-resolved relaxation rates $\Gamma(q)$, calculated from the modal autocorrelation functions, increased with wavenumber and showed a shallow minimum at the lowest modes, as expected from the confinement term of Eq.~\ref{eq:relaxation} (Fig.~\ref{fig:single}F). Together, these results show that the batched workflow retrieves real-space, temporal, spectral and dynamical signatures consistent with the established phenomenology of RBC flickering.

\subsection*{Brightfield videomicroscopy becomes a multiscale mechanical map}

Having established that individual trajectories preserve the expected physics, we applied the workflow simultaneously to all eligible cells of a single brightfield field of view. Figure~\ref{fig:maps} shows how a conventional video is transformed into a mechanical map that preserves both the variation between cells and the variation along each membrane.

The upper panels display cell-resolved maps of the effective Helfrich parameters, inferred by fitting the angular spectrum of each eligible cell to Eq.~\ref{eq:helfrich_model}. Cells of similar appearance in brightfield exhibited distinct effective mechanical states within the same field and recording, so that the mechanical heterogeneity of the sample becomes visible directly on the image. In this field, cells with higher effective bending rigidity also tended to show higher confinement, a covariation of fitted parameters across cells that has also been observed in population-scale flicker spectroscopy of other soft systems \cite{Law2023}. We do not quantify this association here; part of it may arise from the correlation between parameters inherent to a joint fit (see Discussion).

The lower panels extend the mapping from the cell to the subcellular level. For every angular position of each accepted contour, the local fluctuation amplitude, the relative spectral entropy and the short-lag effective diffusion coefficient were calculated and projected back onto the membrane. The amplitude reports the local magnitude of contour motion, the spectral entropy how broadly the local fluctuation power is spread across frequencies, and $D_{\mathrm{eff}}$ the short-lag mobility of the contour, to be read as a dynamical descriptor rather than as an equilibrium diffusion constant. These contour-resolved maps reveal pronounced intracellular heterogeneity: different regions of the same membrane can display distinct amplitudes, temporal complexity and short-lag mobility, consistent with the localized flickering activity previously reported for single RBCs \cite{caselli2024}. The workflow thus links, within a single acquisition, subcellular membrane dynamics, cell-resolved Helfrich parameters and the population of cells in the field.

\subsection*{Population distributions of effective Helfrich parameters across donors and under quercetin}

Parallel processing makes it practical to measure distributions of effective parameters rather than a few selected cells. We used this capability to address two population-level questions: whether mechanical heterogeneity between donors is preserved, and whether a controlled chemical perturbation can be detected against this heterogeneity. RBCs from six healthy donors were incubated for 1~h at 37~$^{\circ}$C with quercetin (15~$\mu$g/mL; 3,294 cells) or without it (control; 1,435 cells), after a common 1-h recovery period, so that both groups shared the same handling and differed only in the treatment.

\begin{figure}[tbp]
\centering
\includegraphics[width=0.85\linewidth]{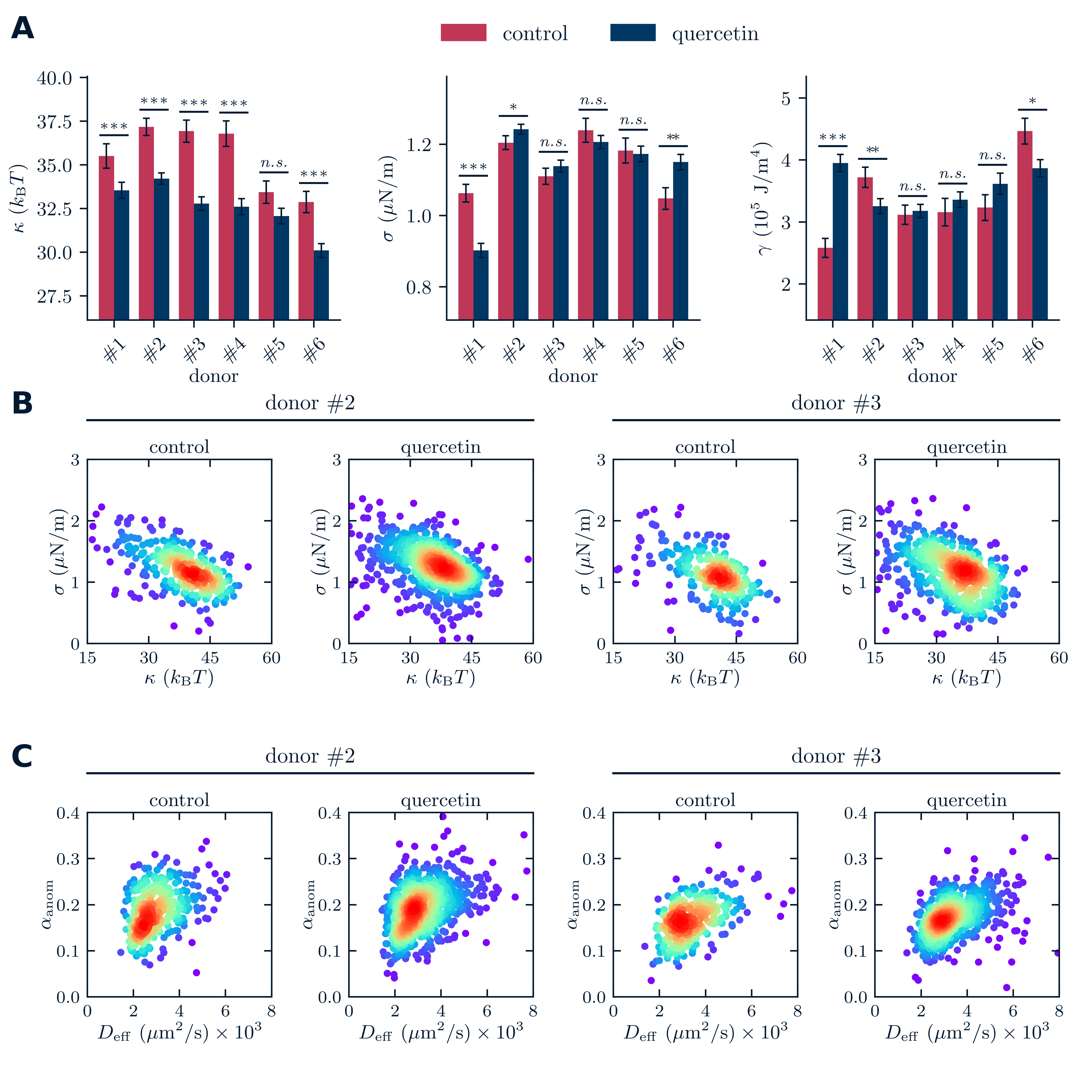}
\caption{\textbf{Population distributions of effective Helfrich parameters across donors and under quercetin.} (\textbf{A}) Mean effective bending rigidity, $\kappa$, tension, $\sigma$, and confinement, $\gamma$, for six healthy donors after 2~h at 37~$^{\circ}$C, untreated (control, red; 1,435 cells) or exposed to quercetin (15~$\mu$g/mL) during the second hour (dark blue; 3,294 cells). Error bars, standard error of the mean. Two-sided Mann--Whitney $U$ test per donor, without correction for multiple comparisons: ***, $p<0.001$; **, $p<0.01$; *, $p<0.05$; n.s., not significant. Cells with a parameter at a fit bound are excluded for that parameter. (\textbf{B}) Cell-resolved $(\kappa,\sigma)$ state spaces for donors \#2 and \#3; cells with $\kappa$ outside 15--60~$k_{\mathrm{B}}T$ are not drawn. (\textbf{C}) Corresponding dynamical state spaces defined by the short-lag effective diffusion coefficient, $D_{\mathrm{eff}}$, and the anomalous exponent, $\alpha_{\mathrm{anom}}$. Each point in B and C represents one eligible RBC; colour denotes the local density of cells in the corresponding state space.}
\label{fig:population}
\end{figure}

Figure~\ref{fig:population}A summarizes the donor means of the three effective Helfrich parameters. In the control group, the effective bending rigidity, tension and confinement varied between donors, confirming that donor-to-donor heterogeneity is resolved by the measurement. Quercetin exposure was associated with a lower effective bending rigidity in all six donors, by 1.4--4.2~$k_{\mathrm{B}}T$ (4--11\% of the donor mean), significantly in five of them ($p<10^{-4}$; donor \#5, $p=0.11$). The effective tension and confinement changed significantly in some donors, but in no common direction.

The cell-resolved distributions in Fig.~\ref{fig:population}B extend these donor summaries into a two-dimensional state space defined by the effective bending rigidity and tension. Each point represents one eligible RBC, and colour encodes the local density of cells. In the two donors shown, the dense core of the quercetin-treated population is displaced towards lower $\kappa$ with respect to the control. The distributions also show an elongated shape, with cells of higher $\kappa$ tending to have lower $\sigma$, a pattern that must be interpreted with care because $\kappa$ and $\sigma$ are estimated from the same spectrum (see Discussion).

Figure~\ref{fig:population}C provides a complementary dynamical state space, defined by $D_{\mathrm{eff}}$ and $\alpha_{\mathrm{anom}}$. The values of $\alpha_{\mathrm{anom}}$, mostly between 0.1 and 0.3, confirm strongly subdiffusive contour dynamics at the cell level. Unlike the effective bending rigidity, these dynamical descriptors changed little with quercetin: their medians differed significantly in only one or two donors each, in no common direction. Taken together, the two state spaces show that population-scale flicker spectroscopy can resolve which aspects of the mechanical phenotype respond to a perturbation and which do not.

\section*{Discussion}

\subsection*{From sequential to simultaneous spectroscopy}

GPU-parallel flicker spectroscopy exploits the physical simultaneity 
of membrane fluctuations within a microscopy recording. Rather than 
accelerating the analysis of individual contours \cite{mell2018}, 
the present architecture increases the number of cells interrogated 
concurrently while retaining their individual fluctuation trajectories. 
Its computational advantage lies in the small marginal tracking cost 
per additional cell over the tested range. More fundamentally, 
parallelization changes the unit of measurement: a recording becomes 
a mechanically characterized ensemble of cells sharing the same 
experimental environment and observation window. This enables a 
direct connection between spatially resolved mechanical maps and 
population statistics.

\subsection*{Complementary routes to high-throughput spectroscopy}

Recent developments in fluctuation spectroscopy illustrate 
complementary routes towards population-scale membrane mechanics. 
Automated microscopy achieves high throughput through sequential 
single-cell acquisition at high temporal resolution \cite{ayazi2026}. 
Beyond RBCs, population-scale fluctuation spectroscopy has revealed 
substantial mechanical heterogeneity in biomolecular condensates 
\cite{Law2023}, with platforms such as FlickerPrint facilitating 
its systematic characterization \cite{Williamson2025}. Our approach 
instead exploits multicellular recordings obtained with conventional 
microscopy. At the present acquisition rate (27.8 frames/s), the 
accessible fluctuation dynamics is restricted to frequencies below 
approximately 14~Hz. This band may contain both thermal and active 
contributions \cite{Rodriguez-Garcia2015-ul}, whose discrimination requires independent physical 
criteria \cite{turlier2016b,diterlizzi2024}. The parallel architecture 
is not intrinsically restricted to this temporal window and could 
be combined with high-speed acquisition to resolve faster membrane 
dynamics.

\subsection*{Multiscale mechanical mapping}

A distinctive outcome of parallel flicker spectroscopy is the 
multiscale representation of membrane mechanics (Fig.~\ref{fig:maps}). 
At the subcellular scale, the contour trajectory $r(\theta,t)$ retains 
the spatial organization and temporal evolution of membrane 
fluctuations. Local fluctuation amplitudes, mobility and spectral 
entropy characterize dynamical heterogeneity along individual 
membranes without assuming a constitutive model. At the cellular 
scale, the angular fluctuation spectrum provides effective estimates 
of bending rigidity, tension and confinement. At the population scale, 
their distributions characterize mechanical diversity among cells 
and donors. These levels are complementary but not interchangeable: 
local fluctuation descriptors characterize membrane dynamics, whereas 
the inferred Helfrich parameters describe the effective mechanics 
of the cell envelope. Their registration onto the original images 
preserves the spatial context of cellular heterogeneity.

\subsection*{Effective mechanics beyond equilibrium}

The confined Helfrich model represents the composite RBC envelope 
through three effective mechanical parameters, incorporating the 
suppression of long-wavelength fluctuations by the cytoskeleton 
\cite{Gov2003}. Their inferred values depend on bilayer elasticity, 
cytoskeletal coupling, cellular geometry and the hydrodynamic 
conditions of the measurement. Metabolically sustained forces can 
further modify the fluctuation spectrum \cite{Rodriguez-Garcia2015-ul}, 
without necessarily altering the underlying elastic constants. 
The equilibrium Helfrich spectrum therefore provides an effective 
mechanical reference for comparing non-equilibrium cellular states, 
rather than a thermodynamic description of active flickering. 
This distinction is particularly relevant given the experimentally 
established violation of the fluctuation--dissipation relation 
\cite{turlier2016b} and the measurable energetic cost of active 
membrane fluctuations \cite{diterlizzi2024,Dorn2026-ju}.

\subsection*{Beyond exponential relaxation}

The dynamical interpretation of flickering requires distinguishing 
elementary membrane modes from their observed contour projections. 
Even exponentially relaxing membrane modes can produce non-exponential 
contour relaxation through the superposition of transverse 
wavevectors. Anomalous bending relaxation has been experimentally 
resolved in vesicles \cite{Arriaga2009,RodriguezGarcia2011}, with 
additional dynamical complexity arising from curvature--dilation 
coupling \cite{RodriguezGarcia2009,Mell2015} and intramembrane 
viscous dissipation \cite{Faizi2024}. Finite optical resolution 
\cite{Rautu2017} and camera exposure \cite{Mell2015} further condition the 
measured fluctuations. Given the limited temporal resolution 
of conventional videomicroscopy, we adopt a pragmatic dynamical 
model based on overdamped elementary membrane modes. Exposure 
correction is evaluated at the level of these modes before 
integration over transverse wavevectors, thereby retaining 
the non-exponential character of the projected relaxation. 
The empirical half-decorrelation rate is used as an operational 
descriptor rather than an intrinsic single-exponential 
relaxation rate. This approach supports comparative mechanical 
phenotyping without attempting to resolve individual relaxation 
mechanisms beyond the instrumental bandwidth.

\subsection*{Mechanical heterogeneity as an observable}

At the population scale, mechanical heterogeneity becomes an object 
of physical characterization rather than merely a source of 
experimental variability. The joint distributions of effective 
parameters (Fig.~\ref{fig:population}) describe the diversity 
of mechanical states sampled within each donor and experimental 
condition. Their interpretation must nevertheless account for the 
structure of the inverse problem. Although confinement, tension 
and bending rigidity predominantly affect different spectral ranges 
\cite{Gov2003,yoon2009}, their joint estimation introduces parameter 
correlations. Instrumental attenuation must also be explicitly 
modelled to avoid attributing suppressed high-wavenumber fluctuations 
to increased bending rigidity (Section~S4). The observed covariation 
of effective parameters may thus reflect both biological heterogeneity 
and inference uncertainty. Against this heterogeneous background, 
quercetin exposure produces a consistent reduction in effective 
bending rigidity across donors (4--11\%), without a common directional 
change in tension or confinement. Rather than establishing a molecular 
mechanism of flavonoid action \cite{pozo-rojas2026}, this experiment 
illustrates the sensitivity of population-scale flicker spectroscopy 
to modest mechanical perturbations.

\subsection*{Fluctuation-based mechano-cytometry}

These capabilities motivate the concept of 
\emph{fluctuation-based mechano-cytometry}: the mechanical 
characterization of cell populations through multivariate 
distributions of effective mechanical parameters and dynamical 
descriptors extracted from spontaneous fluctuations. Unlike 
phenotyping based on externally imposed deformation, this approach 
retains the spontaneous fluctuation trajectories underlying 
mechanical inference. Population distributions can, in principle, 
distinguish collective shifts in mechanical state from changes in 
heterogeneity or the emergence of distinct mechanical subpopulations. 
The present results demonstrate comparisons across donors and 
perturbations, without establishing diagnostic classes. Moreover, 
simultaneous observation provides a common temporal reference for 
future investigations of correlated fluctuations between cells. 
More than five decades after Helfrich's formulation of curvature 
elasticity, parallel flicker spectroscopy thus extends its 
experimental reach towards the collective statistics of living 
membranes.

\subsection*{Limitations}

The experimental bandwidth constrains the physical information 
accessible to the present implementation. Simultaneous multicellular 
imaging relies on a common focal plane, whereas individual deviations 
from equatorial focus affect the measured fluctuation spectra 
\cite{ayazi2026}. Finite optical depth of field also modifies the 
observed contour spectrum \cite{Rautu2017}, an effect not explicitly 
accounted for in the present model. The frame rate (27.8 frames/s) 
and exposure time (10~ms) limit the resolution of fast membrane 
dynamics. Exposure correction therefore relies on an assumed 
mean viscosity, and thermal and active contributions cannot be 
independently resolved.

Mechanical inference is conditioned on the confined Helfrich 
description and the correlations between jointly estimated 
parameters. A fraction of the estimates reach the fitting bounds, 
particularly for confinement when its spectral contribution is 
not experimentally resolved (Section~S4). While localization 
uncertainty and the incidence of fit-bound estimates are quantified, 
systematic effects associated with focal position, optical depth 
of field and viscosity remain unquantified.

The present implementation targets isolated normocytic discocytes 
to ensure reliable contour tracking. Morphological eligibility 
thus conditions the inferred population distributions and excludes 
cell shapes potentially relevant to pathological phenotypes. The 
eligibility classifier was developed for a specific imaging 
configuration using single-expert annotations, with residual 
ambiguity in morphological selection (Section~S1). Its 
generalizability across imaging systems, sample preparations 
and pathological phenotypes remains to be established. Population-level 
conclusions are restricted to the six healthy donors studied. 
Computational scalability has been demonstrated for batched contour 
tracking and motion correction over one to seven cells per field, 
rather than for the complete analysis workflow or denser 
cell populations.

\subsection*{Outlook}

Parallel flicker spectroscopy opens new experimental directions 
in population-scale membrane biophysics. Perturbation experiments 
could probe the evolution of mechanical state distributions 
while tracking the response of individual cells. Simultaneous 
observation further provides access to intercellular fluctuation 
correlations under shared experimental conditions, potentially 
revealing collective membrane dynamics. The availability of 
cell-resolved fluctuation trajectories also enables statistical 
approaches beyond the Helfrich reference, including mode coupling, 
time-reversal asymmetry and comparisons between temporal and 
ensemble statistics. Combined with higher temporal resolution 
and appropriate inference methods, these approaches could extend 
fluctuation-based mechano-cytometry towards the characterization 
of metabolically driven membrane dynamics in RBC populations 
\cite{turlier2016b,diterlizzi2024}. Beyond erythrocytes, this 
paradigm could turn spontaneous shape fluctuations into a general 
mechanical readout of living cell populations.

\section*{Conclusion}

GPU-parallel flicker spectroscopy extends membrane fluctuation 
analysis from individual RBCs to simultaneously observed cell 
populations. The method preserves cell-resolved fluctuation 
trajectories with a small marginal tracking cost, enabling 
multiscale mapping of local membrane dynamics, effective 
Helfrich mechanics and population distributions. Its application 
to six healthy donors demonstrates sensitivity to mechanical 
heterogeneity and controlled membrane perturbations. More than 
five decades after Helfrich established curvature elasticity 
as a constitutive principle of fluid membranes, parallel 
flicker spectroscopy brings its experimental reach to the 
population scale. This provides a physical and technological 
foundation for \emph{fluctuation-based mechano-cytometry}.

\section*{Data and Code Availability}
The data supporting the findings of this study are available from the
corresponding author upon reasonable request. Raw microscopy recordings were
obtained from human donors and will be shared in de-identified form, subject to
the conditions of the ethical approval under which they were collected. The
analysis code and the trained model weights are subject to European patent
application EP 26383431.9 and are available from the corresponding author upon
request. Access will be granted after evaluation of each request and under the
conditions established for the protected method.

\section*{Author Contributions}

J.B.G. performed data curation, formal analysis, investigation, methodology, software development and visualization, and wrote the original draft. S.M.-Q. contributed to conceptualization, data curation, investigation, methodology and resources. C.V.-G. contributed to data curation, investigation, methodology and resources. C.d.P.-R. contributed to data curation, methodology and validation, and reviewed and edited the manuscript. L.\'A.P. reviewed and edited the manuscript. J.M.S.V. contributed to funding acquisition and resources, and reviewed and edited the manuscript. F.D.d.M. supervised the work and reviewed the manuscript. F.M. contributed to conceptualization, methodology and validation, and reviewed and edited the manuscript. D.H.-A. contributed to conceptualization, funding acquisition, methodology, project administration, supervision, validation and visualization, and reviewed and edited the manuscript.

\section*{Declaration of Interests}

J.B.G., C.d.P.-R., S.M.-Q., D.H.-A. and F.M. are inventors on European patent
application EP 26383431.9, filed on 6 October 2026, ``Method for Automated Analysis of Biological Images'',
which covers the method described in this article. The other authors declare no
competing interests.

\section*{Declaration of Generative AI and AI-Assisted Technologies}

During the preparation of this work, the authors used generative-AI tools for language editing, \LaTeX{} typesetting and software-development assistance. Generative AI was not used to generate the study design, experiments, data analysis, results or conclusions. The authors reviewed and edited all content and take full responsibility for the manuscript.

\section*{Acknowledgments}

The authors thank the volunteer blood donors for their participation.
This work was supported by the Spanish Ministry of Science, 
Innovation and Universities through the Spanish State Research 
Agency (MICIU/AEI/10.13039/501100011033) under the coordinated 
research project PID2025-171351N (PID2025-171351N-C31 to F.M. 
and PID2025-171351N-C32 to D.H.-A.) and project TED2021-132296. Further support was provided 
by grant CPP2024-011880, the BBVA Foundation through its 
Fundamentos 2025 Research Programme, and Comunidad de Madrid 
under grant SAL-2025/SAL-GL-1365 (all to F.M.). Additional 
support was provided by Universidad Francisco de Vitoria 
(UFV2025-55-RBC-UFV), Comunidad de Madrid under grant 
TEC-2024/COM-322 (IDEALCV-CM), and the Programa J\'ovenes 
Investigadores 2025 (to J.B.G.). This work was also supported 
by the TECT-CI5G project, 
``Tecnolog\'ias Transformadoras en Ciberseguridad: Aprendizaje 
Profundo y Miner\'ia de Grafos para la Inteligencia en Tr\'afico 
de Red 5G'' (CPP2023-010710), funded by 
MICIU/AEI/10.13039/501100011033 and the European Regional 
Development Fund (ERDF), European Union.

\bibliographystyle{unsrtnat}
\bibliography{references}

\begin{thebibliography}{50}
\providecommand{\natexlab}[1]{#1}
\providecommand{\url}[1]{\texttt{#1}}
\expandafter\ifx\csname urlstyle\endcsname\relax
  \providecommand{\doi}[1]{doi: #1}\else
  \providecommand{\doi}{doi: \begingroup \urlstyle{rm}\Url}\fi

\bibitem[Helfrich(1973)]{Helfrich1973}
W.~Helfrich.
\newblock Elastic properties of lipid bilayers: theory and possible
  experiments.
\newblock \emph{Z. Naturforsch. C}, 28\penalty0 (11):\penalty0 693--703, 1973.
\newblock \doi{10.1515/znc-1973-11-1209}.

\bibitem[Deuling and Helfrich(1976)]{Deuling1976-ep}
H~J Deuling and W~Helfrich.
\newblock Red blood cell shapes as explained on the basis of curvature
  elasticity.
\newblock \emph{Biophys. J.}, 16\penalty0 (8):\penalty0 861--868, August 1976.
\newblock \doi{10.1016/S0006-3495(76)85736-0}.

\bibitem[Helfrich(1978)]{Helfrich1978}
W.~Helfrich.
\newblock Steric interaction of fluid membranes in multilayer systems.
\newblock \emph{Z. Naturforsch. A}, 33\penalty0 (3):\penalty0 305--315, 1978.
\newblock \doi{10.1515/zna-1978-0308}.

\bibitem[Terzi and Deserno(2017)]{Terzi2017}
M.~Mert Terzi and Markus Deserno.
\newblock Novel tilt-curvature coupling in lipid membranes.
\newblock \emph{The Journal of Chemical Physics}, 147\penalty0 (8):\penalty0
  084702, 2017.
\newblock \doi{10.1063/1.4990404}.

\bibitem[Pinigin et~al.(2020)Pinigin, Kuzmin, Akimov, and
  Galimzyanov]{Pinigin2020}
Konstantin~V. Pinigin, Peter~I. Kuzmin, Sergey~A. Akimov, and Timur~R.
  Galimzyanov.
\newblock Additional contributions to elastic energy of lipid membranes:
  Tilt-curvature coupling and curvature gradient.
\newblock \emph{Physical Review E}, 102\penalty0 (4):\penalty0 042406, 2020.
\newblock \doi{10.1103/PhysRevE.102.042406}.

\bibitem[Hossein et~al.(2024)Hossein, Beaven, Sapp, and Sodt]{Hossein2024}
Amirali Hossein, Andrew~H. Beaven, Kayla Sapp, and Alexander~J. Sodt.
\newblock Softening in two-component lipid mixtures by spontaneous curvature
  variance.
\newblock \emph{The Journal of Physical Chemistry B}, 128\penalty0
  (26):\penalty0 6317--6326, 2024.
\newblock \doi{10.1021/acs.jpcb.3c08117}.

\bibitem[P{\'e}cr{\'e}aux et~al.(2004)P{\'e}cr{\'e}aux, D{\"o}bereiner, Prost,
  Joanny, and Bassereau]{Pecreaux2004}
J.~P{\'e}cr{\'e}aux, H.-G. D{\"o}bereiner, J.~Prost, J.-F. Joanny, and
  P.~Bassereau.
\newblock Refined contour analysis of giant unilamellar vesicles.
\newblock \emph{The European Physical Journal E}, 13\penalty0 (3):\penalty0
  277--290, 2004.
\newblock \doi{10.1140/epje/i2004-10001-9}.

\bibitem[Rautu et~al.(2017)Rautu, Orsi, Di~Michele, Rowlands, Cicuta, and
  Turner]{Rautu2017}
S.~Alex Rautu, Davide Orsi, Lorenzo Di~Michele, George Rowlands, Pietro Cicuta,
  and Matthew~S. Turner.
\newblock The role of optical projection in the analysis of membrane
  fluctuations.
\newblock \emph{Soft Matter}, 13\penalty0 (19):\penalty0 3480--3483, 2017.
\newblock \doi{10.1039/c7sm00108h}.

\bibitem[Faizi et~al.(2020)Faizi, Reeves, Georgiev, Vlahovska, and
  Dimova]{Faizi2020}
Hammad~A. Faizi, Cody~J. Reeves, Vasil~N. Georgiev, Petia~M. Vlahovska, and
  Rumiana Dimova.
\newblock Fluctuation spectroscopy of giant unilamellar vesicles using confocal
  and phase contrast microscopy.
\newblock \emph{Soft Matter}, 16:\penalty0 8996--9001, 2020.
\newblock \doi{10.1039/D0SM00943A}.

\bibitem[Arriaga et~al.(2009)Arriaga, L{\'o}pez-Montero, Orts-Gil, Farago,
  Hellweg, and Monroy]{Arriaga2009}
Laura~R. Arriaga, Iv{\'a}n L{\'o}pez-Montero, Guillermo Orts-Gil, Bela Farago,
  Thomas Hellweg, and Francisco Monroy.
\newblock Fluctuation dynamics of spherical vesicles: Frustration of regular
  bulk dissipation into subdiffusive relaxation.
\newblock \emph{Physical Review E}, 80\penalty0 (3):\penalty0 031908, 2009.
\newblock \doi{10.1103/PhysRevE.80.031908}.

\bibitem[Rodr{\'i}guez-Garc{\'i}a et~al.(2011)Rodr{\'i}guez-Garc{\'i}a, Mell,
  L{\'o}pez-Montero, and Monroy]{RodriguezGarcia2011}
R.~Rodr{\'i}guez-Garc{\'i}a, M.~Mell, I.~L{\'o}pez-Montero, and F.~Monroy.
\newblock Subdiffusive fluctuation dynamics of rigid membranes as resolved by
  ultrafast videomicroscopy.
\newblock \emph{EPL}, 94\penalty0 (2):\penalty0 28009, 2011.
\newblock \doi{10.1209/0295-5075/94/28009}.

\bibitem[Rodr{\'i}guez-Garc{\'i}a et~al.(2009)Rodr{\'i}guez-Garc{\'i}a,
  Arriaga, Mell, Moleiro, L{\'o}pez-Montero, and Monroy]{RodriguezGarcia2009}
R.~Rodr{\'i}guez-Garc{\'i}a, L.~R. Arriaga, M.~Mell, L.~H. Moleiro,
  I.~L{\'o}pez-Montero, and F.~Monroy.
\newblock Bimodal spectrum for the curvature fluctuations of bilayer vesicles:
  Pure bending plus hybrid curvature-dilation modes.
\newblock \emph{Physical Review Letters}, 102\penalty0 (12):\penalty0 128101,
  2009.
\newblock \doi{10.1103/PhysRevLett.102.128101}.

\bibitem[Mell et~al.(2015)Mell, Moleiro, Hertle, L{\'o}pez-Montero, Cao,
  Fouquet, Hellweg, and Monroy]{Mell2015}
Michael Mell, Lara~H. Moleiro, Yvonne Hertle, Iv{\'a}n L{\'o}pez-Montero,
  Francisco~J. Cao, Peter Fouquet, Thomas Hellweg, and Francisco Monroy.
\newblock Fluctuation dynamics of bilayer vesicles with intermonolayer sliding:
  Experiment and theory.
\newblock \emph{Chemistry and Physics of Lipids}, 185:\penalty0 61--77, 2015.
\newblock \doi{10.1016/j.chemphyslip.2014.11.005}.

\bibitem[Faizi et~al.(2024)Faizi, Granek, and Vlahovska]{Faizi2024}
Hammad~A. Faizi, Rony Granek, and Petia~M. Vlahovska.
\newblock Curvature fluctuations of fluid vesicles reveal hydrodynamic
  dissipation within the bilayer.
\newblock \emph{Proceedings of the National Academy of Sciences}, 121\penalty0
  (44):\penalty0 e2413557121, 2024.
\newblock \doi{10.1073/pnas.2413557121}.

\bibitem[Mohandas and Gallagher(2008)]{Mohandas2008-ts}
Narla Mohandas and Patrick~G Gallagher.
\newblock Red cell membrane: past, present, and future.
\newblock \emph{Blood}, 112\penalty0 (10):\penalty0 3939--3948, November 2008.
\newblock \doi{10.1182/blood-2008-07-161166}.

\bibitem[Li et~al.(2023)Li, Chen, Xu, He, Dong, Zhang, and Gao]{Li2023-bm}
Ningning Li, Siyi Chen, Kui Xu, Meng-Ting He, Meng-Qiu Dong, Qiangfeng~Cliff
  Zhang, and Ning Gao.
\newblock Structural basis of membrane skeleton organization in red blood
  cells.
\newblock \emph{Cell}, 186\penalty0 (9):\penalty0 1912--1929.e18, April 2023.
\newblock \doi{10.1016/j.cell.2023.03.017}.

\bibitem[Peng et~al.(2013)Peng, Li, Pivkin, Dao, Karniadakis, and
  Suresh]{peng2013}
Zhangli Peng, Xuejin Li, Igor~V. Pivkin, Ming Dao, George~E. Karniadakis, and
  Subra Suresh.
\newblock Lipid bilayer and cytoskeletal interactions in a red blood cell.
\newblock \emph{Proceedings of the National Academy of Sciences}, 110\penalty0
  (33):\penalty0 13356--13361, August 2013.
\newblock \doi{10.1073/pnas.1311827110}.

\bibitem[Brochard and Lennon(1975)]{Brochard1975}
F.~Brochard and J.~F. Lennon.
\newblock Frequency spectrum of the flicker phenomenon in erythrocytes.
\newblock \emph{J. Phys. (Paris)}, 36\penalty0 (11):\penalty0 1035--1047, 1975.
\newblock \doi{10.1051/jphys:0197500360110103500}.

\bibitem[Strey et~al.(1995)Strey, Peterson, and Sackmann]{Strey1995}
H.~Strey, M.~Peterson, and E.~Sackmann.
\newblock Measurement of erythrocyte membrane elasticity by flicker eigenmode
  decomposition.
\newblock \emph{Biophys. J.}, 69\penalty0 (2):\penalty0 478--488, 1995.
\newblock \doi{10.1016/S0006-3495(95)79921-0}.

\bibitem[Yoon et~al.(2009)Yoon, Hong, Brown, Kim, Kang, Lew, and
  Cicuta]{yoon2009}
Young-Zoon Yoon, Ha~Hong, Aidan Brown, Dong~Chung Kim, Dae~Joon Kang,
  Virgilio~L. Lew, and Pietro Cicuta.
\newblock Flickering analysis of erythrocyte mechanical properties: Dependence
  on oxygenation level, cell shape, and hydration level.
\newblock \emph{Biophysical Journal}, 97\penalty0 (6):\penalty0 1606--1615,
  September 2009.
\newblock ISSN 0006-3495.
\newblock \doi{10.1016/j.bpj.2009.06.028}.

\bibitem[Gov et~al.(2003)Gov, Zilman, and Safran]{Gov2003}
N.~Gov, A.~G. Zilman, and S.~Safran.
\newblock Cytoskeleton confinement and tension of red blood cell membranes.
\newblock \emph{Phys. Rev. Lett.}, 90\penalty0 (22):\penalty0 228101, 2003.
\newblock \doi{10.1103/PhysRevLett.90.228101}.

\bibitem[Park et~al.(2010{\natexlab{a}})Park, Best, Badizadegan, Dasari, Feld,
  Kuriabova, Henle, Levine, and Popescu]{Park2010shape}
YongKeun Park, Catherine~A. Best, Kamran Badizadegan, Ramachandra~R. Dasari,
  Michael~S. Feld, Tatiana Kuriabova, Mark~L. Henle, Alex~J. Levine, and
  Gabriel Popescu.
\newblock Measurement of red blood cell mechanics during morphological changes.
\newblock \emph{Proceedings of the National Academy of Sciences}, 107\penalty0
  (15):\penalty0 6731--6736, 2010{\natexlab{a}}.
\newblock \doi{10.1073/pnas.0909533107}.

\bibitem[Rodr{\'\i}guez-Garc{\'\i}a et~al.(2015)Rodr{\'\i}guez-Garc{\'\i}a,
  L{\'o}pez-Montero, Mell, Egea, Gov, and Monroy]{Rodriguez-Garcia2015-ul}
Ruddi Rodr{\'\i}guez-Garc{\'\i}a, Iv{\'a}n L{\'o}pez-Montero, Michael Mell,
  Gustavo Egea, Nir~S Gov, and Francisco Monroy.
\newblock Direct cytoskeleton forces cause membrane softening in red blood
  cells.
\newblock \emph{Biophys. J.}, 108\penalty0 (12):\penalty0 2794--2806, June
  2015.
\newblock \doi{10.1016/j.bpj.2015.05.005}.

\bibitem[Moleiro et~al.(2025)Moleiro, Herr{\'a}ez-Aguilar,
  Sol{\'\i}s-Fern{\'a}ndez, Caselli, Dargel, Dodero, Bautista, Hellweg, and
  Monroy]{Moleiro2025}
Lara~H. Moleiro, Diego Herr{\'a}ez-Aguilar, Guillermo Sol{\'\i}s-Fern{\'a}ndez,
  Niccol{\`o} Caselli, Carina Dargel, Ver{\'o}nica~I. Dodero, Jos{\'e}~M.
  Bautista, Thomas Hellweg, and Francisco Monroy.
\newblock Mechanical adaptivity of red blood cell flickering to extrinsic
  membrane stiffening by the solid-like biosurfactant $\beta$-{A}escin.
\newblock \emph{Biophys. J.}, 124:\penalty0 1478--1495, 2025.
\newblock \doi{10.1016/j.bpj.2025.03.027}.

\bibitem[del {Pozo-Rojas} et~al.(2026)del {Pozo-Rojas}, {Montalvo-Quir{\'o}s},
  Rufo, Bueno, Calero, Monroy, and {Herr{\'a}ez-Aguilar}]{pozo-rojas2026}
Carlos del {Pozo-Rojas}, Sandra {Montalvo-Quir{\'o}s}, Lourdes Rufo,
  Jos{\'e}~Mar{\'i}a Bueno, Macarena Calero, Francisco Monroy, and Diego
  {Herr{\'a}ez-Aguilar}.
\newblock Computational {{Microscopy Reveals Compound-Specific Flickering
  Phenotypes}} of {{Red Blood Cells Under Flavonoid Exposure}}.
\newblock \emph{Membranes}, 16\penalty0 (3):\penalty0 95, March 2026.
\newblock ISSN 2077-0375.
\newblock \doi{10.3390/membranes16030095}.

\bibitem[Hernando-Ospina et~al.(2025)Hernando-Ospina, Calero, Sol{\'\i}s,
  Azc{\'a}rate, Herr{\'a}ez-Aguilar, Caselli, Moleiro, Segovia, Bautista, and
  Monroy]{Hernando-Ospina2025-mm}
Natalia Hernando-Ospina, Macarena Calero, Guillermo Sol{\'\i}s, Isabel~G
  Azc{\'a}rate, Diego Herr{\'a}ez-Aguilar, Niccol{\`o} Caselli, Lara~H Moleiro,
  Jose-Carlos Segovia, Jos{\'e}~M Bautista, and Francisco Monroy.
\newblock Metabolic rigidity as a mechanical barrier to malaria: Flickering
  loss in {PKLR-deficient} erythrocytes.
\newblock \emph{FASEB J.}, 39\penalty0 (22):\penalty0 e71234, November 2025.
\newblock \doi{10.1096/fj.202502505R}.

\bibitem[Caselli et~al.(2024)Caselli, Garc{\'\i}a-Verdugo, Calero,
  Hernando-Ospina, Santiago, Herr{\'a}ez-Aguilar, and Monroy]{caselli2024}
Niccol{\`o} Caselli, Mario Garc{\'\i}a-Verdugo, Macarena Calero, Natalia
  Hernando-Ospina, Jos{\'e}~A. Santiago, Diego Herr{\'a}ez-Aguilar, and
  Francisco Monroy.
\newblock Red blood cell flickering activity locally controlled by holographic
  optical tweezers.
\newblock \emph{iScience}, 27\penalty0 (6):\penalty0 109915, 2024.
\newblock \doi{10.1016/j.isci.2024.109915}.

\bibitem[Betz et~al.(2009)Betz, Lenz, Joanny, and Sykes]{betz2009}
Timo Betz, Martin Lenz, Jean-Fran{\c c}ois Joanny, and C{\'e}cile Sykes.
\newblock Atp-dependent mechanics of red blood cells.
\newblock \emph{Proceedings of the National Academy of Sciences}, 106\penalty0
  (36):\penalty0 15320--15325, September 2009.
\newblock \doi{10.1073/pnas.0904614106}.

\bibitem[Park et~al.(2010{\natexlab{b}})Park, Best, Auth, Gov, Safran, Popescu,
  Suresh, and Feld]{Park2010}
Y.~Park, C.~A. Best, T.~Auth, N.~S. Gov, S.~A. Safran, G.~Popescu, S.~Suresh,
  and M.~S. Feld.
\newblock Metabolic remodeling of the human red blood cell membrane.
\newblock \emph{Proc. Natl. Acad. Sci. USA}, 107\penalty0 (4):\penalty0
  1289--1294, 2010{\natexlab{b}}.
\newblock \doi{10.1073/pnas.0910785107}.

\bibitem[Turlier et~al.(2016)Turlier, Fedosov, Audoly, Auth, Gov, Sykes,
  Joanny, Gompper, and Betz]{turlier2016b}
H.~Turlier, D.~A. Fedosov, B.~Audoly, T.~Auth, N.~S. Gov, C.~Sykes, J.-F.
  Joanny, G.~Gompper, and T.~Betz.
\newblock Equilibrium physics breakdown reveals the active nature of red blood
  cell flickering.
\newblock \emph{Nature Physics}, 12\penalty0 (5):\penalty0 513--519, May 2016.
\newblock ISSN 1745-2473, 1745-2481.
\newblock \doi{10.1038/nphys3621}.

\bibitem[Di~Terlizzi et~al.(2024)Di~Terlizzi, Gironella, Herr{\'a}ez-Aguilar,
  Betz, Monroy, Baiesi, and Ritort]{diterlizzi2024}
Ivan Di~Terlizzi, Marta Gironella, Diego Herr{\'a}ez-Aguilar, Timo Betz,
  Francisco Monroy, Marco Baiesi, and Felix Ritort.
\newblock Variance sum rule for entropy production.
\newblock \emph{Science}, 383\penalty0 (6686):\penalty0 971--976, 2024.
\newblock \doi{10.1126/science.adh1823}.

\bibitem[Dorn et~al.(2026)Dorn, Luque-Rioja, Calero, Herr{\'a}ez-Aguilar,
  Monroy, and Caselli]{Dorn2026-ju}
Arnau Dorn, Clara Luque-Rioja, Macarena Calero, Diego Herr{\'a}ez-Aguilar,
  Francisco Monroy, and Niccol{\`o} Caselli.
\newblock Active force dynamics in red blood cells under non-invasive optical
  tweezers.
\newblock \emph{Adv. Sci. (Weinh.)}, 13\penalty0 (10):\penalty0 e14778,
  February 2026.
\newblock \doi{10.1002/advs.202514778}.

\bibitem[Krishnevskaya et~al.(2023)Krishnevskaya, Molero, Ancochea,
  Hern{\'a}ndez, and Vives-Corrons]{Krishnevskaya2023-di}
Elena Krishnevskaya, Marta Molero, {\'A}gueda Ancochea, Ines Hern{\'a}ndez, and
  Joan-Lluis Vives-Corrons.
\newblock New-generation ektacytometry study of red blood cells in different
  hemoglobinopathies and thalassemia.
\newblock \emph{Thalass. Rep.}, 13\penalty0 (1):\penalty0 70--76, February
  2023.
\newblock \doi{10.3390/thalassrep13010007}.

\bibitem[Chen et~al.(2022)Chen, Guo, Bian, and Zhao]{Chen2022-kr}
Hanxu Chen, Jiahui Guo, Feika Bian, and Yuanjin Zhao.
\newblock Microfluidic technologies for cell deformability cytometry.
\newblock \emph{Smart Med.}, 1\penalty0 (1):\penalty0 e20220001, December 2022.
\newblock \doi{10.1002/smmd.20220001}.

\bibitem[Otto et~al.(2015)Otto, Rosendahl, Mietke, Golfier, Herold, Klaue,
  Girardo, Pagliara, Ekpenyong, Jacobi, Wobus, T{\"o}pfner, Keyser, Mansfeld,
  Fischer-Friedrich, and Guck]{otto2015}
Oliver Otto, Philipp Rosendahl, Alexander Mietke, Simon Golfier, Christian
  Herold, David Klaue, Sebastien Girardo, Stefano Pagliara, Andrew Ekpenyong,
  Arne Jacobi, Martin Wobus, Niels T{\"o}pfner, Ulrich~F. Keyser, Jan Mansfeld,
  Elisabeth Fischer-Friedrich, and Jochen Guck.
\newblock Real-time deformability cytometry: On-the-fly cell mechanical
  phenotyping.
\newblock \emph{Nature Methods}, 12\penalty0 (3):\penalty0 199--202, 2015.
\newblock \doi{10.1038/nmeth.3281}.

\bibitem[Barns et~al.(2017)Barns, Balanant, Sauret, Flower, Saha, and
  Gu]{Barns2017-hl}
Sarah Barns, Marie~Anne Balanant, Emilie Sauret, Robert Flower, Suvash Saha,
  and Yuantong Gu.
\newblock Investigation of red blood cell mechanical properties using {AFM}
  indentation and coarse-grained particle method.
\newblock \emph{Biomed. Eng. Online}, 16\penalty0 (1):\penalty0 140, December
  2017.
\newblock \doi{10.1186/s12938-017-0429-5}.

\bibitem[Gironella-Torrent et~al.(2024)Gironella-Torrent, Bergamaschi, Sorkin,
  Wuite, and Ritort]{Gironella-Torrent2024}
Marta Gironella-Torrent, Giulia Bergamaschi, Raya Sorkin, Gijs J~L Wuite, and
  Felix Ritort.
\newblock Viscoelastic phenotyping of red blood cells.
\newblock \emph{Biophys. J.}, 123\penalty0 (7):\penalty0 770--781, April 2024.
\newblock \doi{10.1016/j.bpj.2024.01.019}.

\bibitem[Kumari et~al.(2024)Kumari, Mehendale, Roy, Sen, Mitra, and
  Paul]{Kumari2024}
Savita Kumari, Ninad Mehendale, Tanusri Roy, Shamik Sen, Dhrubaditya Mitra, and
  Debjani Paul.
\newblock Measuring red blood cell deformability and its heterogeneity using a
  fast microfluidic device.
\newblock \emph{Cell Reports Physical Science}, 5\penalty0 (8):\penalty0
  102052, 2024.
\newblock \doi{10.1016/j.xcrp.2024.102052}.

\bibitem[Usenik et~al.(2011)Usenik, Vrtovec, Pernu{\v s}, and
  Likar]{usenik2011}
Peter Usenik, Toma{\v z} Vrtovec, Franjo Pernu{\v s}, and Bo{\v s}tjan Likar.
\newblock Automated tracking and analysis of phospholipid vesicle contours in
  phase contrast microscopy images.
\newblock \emph{Medical \& Biological Engineering \& Computing}, 49:\penalty0
  957--966, 2011.
\newblock \doi{10.1007/s11517-011-0789-0}.

\bibitem[Mell and Monroy(2018)]{mell2018}
Michael Mell and Francisco Monroy.
\newblock A gradient-based, gpu-accelerated, high-precision
  contour-segmentation algorithm with application to cell membrane fluctuation
  spectroscopy.
\newblock \emph{PLOS ONE}, 13\penalty0 (12):\penalty0 e0207376, December 2018.
\newblock ISSN 1932-6203.
\newblock \doi{10.1371/journal.pone.0207376}.

\bibitem[Ayazi et~al.(2026)Ayazi, Kotar, Rayner, and Cicuta]{ayazi2026}
Filip Ayazi, Jurij Kotar, Julian~C. Rayner, and Pietro Cicuta.
\newblock Robust high-throughput flickering spectroscopy for measurements of
  red blood cell membrane mechanics.
\newblock \emph{bioRxiv}, 2026.
\newblock \doi{10.64898/2026.09.16.751779}.
\newblock Preprint.

\bibitem[Law et~al.(2023)Law, Jones, Stevenson, Williamson, Turner,
  Kusumaatmaja, and Grellscheid]{Law2023}
Jack~O. Law, Carl~M. Jones, Thomas Stevenson, Thomas~A. Williamson, Matthew~S.
  Turner, Halim Kusumaatmaja, and Sushma~N. Grellscheid.
\newblock A bending rigidity parameter for stress granule condensates.
\newblock \emph{Sci. Adv.}, 9\penalty0 (20):\penalty0 eadg0432, 2023.
\newblock \doi{10.1126/sciadv.adg0432}.

\bibitem[Williamson et~al.(2025)Williamson, Law, Stevenson, Wolf, Jones,
  Tonnessen, Grellscheid, and Kusumaatmaja]{Williamson2025}
Thomas Williamson, Jack~O. Law, Thomas Stevenson, Fynn Wolf, Carl~M. Jones,
  Endre Tonnessen, Sushma~Nagaraja Grellscheid, and Halim Kusumaatmaja.
\newblock Non-invasive measurement of biomolecular condensate interfacial
  tension and bending rigidity.
\newblock \emph{Cell Reports Methods}, 5\penalty0 (12):\penalty0 101223, 2025.
\newblock \doi{10.1016/j.crmeth.2025.101223}.

\bibitem[Redmon et~al.(2016)Redmon, Divvala, Girshick, and
  Farhadi]{Redmon2016-kt}
Joseph Redmon, Santosh Divvala, Ross Girshick, and Ali Farhadi.
\newblock You only look once: Unified, real-time object detection.
\newblock In \emph{2016 {IEEE} Conference on Computer Vision and Pattern
  Recognition ({CVPR})}, pages 779--788. IEEE, June 2016.
\newblock \doi{10.1109/CVPR.2016.91}.

\bibitem[Jocher et~al.(2023)Jocher, Chaurasia, and Qiu]{Jocher2023-yolov8}
Glenn Jocher, Ayush Chaurasia, and Jing Qiu.
\newblock Ultralytics {YOLOv8}, 2023.
\newblock URL \url{https://github.com/ultralytics/ultralytics}.
\newblock Software, AGPL-3.0 license.

\bibitem[Lahiri(2023)]{Lahiri2023-bccd}
Jeet~B. Lahiri.
\newblock Blood cell segmentation dataset.
\newblock Kaggle,
  https://www.kaggle.com/datasets/jeetblahiri/bccd-dataset-with-mask, 2023.

\bibitem[Loshchilov and Hutter(2019)]{Loshchilov2019-adamw}
Ilya Loshchilov and Frank Hutter.
\newblock Decoupled weight decay regularization.
\newblock In \emph{International Conference on Learning Representations
  ({ICLR})}, 2019.

\bibitem[Deng et~al.(2009)Deng, Dong, Socher, Li, Li, and
  Fei-Fei]{Deng2009-imagenet}
Jia Deng, Wei Dong, Richard Socher, Li-Jia Li, Kai Li, and Li~Fei-Fei.
\newblock {ImageNet}: A large-scale hierarchical image database.
\newblock In \emph{2009 {IEEE} Conference on Computer Vision and Pattern
  Recognition ({CVPR})}, pages 248--255, 2009.
\newblock \doi{10.1109/CVPR.2009.5206848}.

\bibitem[He et~al.(2016)He, Zhang, Ren, and Sun]{he2016deep}
Kaiming He, Xiangyu Zhang, Shaoqing Ren, and Jian Sun.
\newblock Deep residual learning for image recognition.
\newblock In \emph{Proceedings of the IEEE conference on computer vision and
  pattern recognition}, pages 770--778, 2016.
\newblock \doi{10.1109/CVPR.2016.90}.

\bibitem[Paszke et~al.(2019)Paszke, Gross, Massa, Lerer, Bradbury, Chanan,
  Killeen, Lin, Gimelshein, Antiga, Desmaison, K{\"o}pf, Yang, DeVito, Raison,
  Tejani, Chilamkurthy, Steiner, Fang, Bai, and Chintala]{Paszke2019-pytorch}
Adam Paszke, Sam Gross, Francisco Massa, Adam Lerer, James Bradbury, Gregory
  Chanan, Trevor Killeen, Zeming Lin, Natalia Gimelshein, Luca Antiga, Alban
  Desmaison, Andreas K{\"o}pf, Edward Yang, Zach DeVito, Martin Raison, Alykhan
  Tejani, Sasank Chilamkurthy, Benoit Steiner, Lu~Fang, Junjie Bai, and Soumith
  Chintala.
\newblock {PyTorch}: An imperative style, high-performance deep learning
  library.
\newblock In \emph{Advances in Neural Information Processing Systems 32
  ({NeurIPS})}, pages 8024--8035, 2019.

\end{thebibliography}

\clearpage
\setcounter{section}{0}\setcounter{figure}{0}\setcounter{table}{0}\setcounter{equation}{0}
\renewcommand{\thesection}{S\arabic{section}}
\renewcommand{\thefigure}{S\arabic{figure}}
\renewcommand{\thetable}{S\arabic{table}}
\renewcommand{\theequation}{S\arabic{equation}}
\renewcommand{\theHsection}{S\arabic{section}}
\renewcommand{\theHfigure}{S\arabic{figure}}
\renewcommand{\theHtable}{S\arabic{table}}
\renewcommand{\theHequation}{S\arabic{equation}}

\begin{center}
{\Large\bfseries Supporting Material}\\[0.6em]
{\large GPU-parallel flicker spectroscopy of red blood cell populations}
\end{center}
\vspace{1em}

This Supporting Material describes the eligibility gate and its yield (Section~\ref{sec:gate}), the batched tracking stage and its benchmark (Section~\ref{sec:gpu}), the estimation of the contour-localization precision (Section~\ref{sec:loc}), the confined Helfrich model and the fitting procedure (Section~\ref{sec:helfrich}), and the definitions of the dynamical descriptors (Section~\ref{sec:dyn}). Equations, figures and sections of the main text are cited without the prefix S.

\section{Detection, eligibility classifier and yield}
\label{sec:gate}

\subsection*{Two-stage gate}

Candidate cells were detected by YOLOv8n on the first frame of each video, and every candidate was then scored by the ResNet18 eligibility classifier (main text, Materials and Methods). Only candidates with a classifier output $P>0.2$ entered contour tracking and mechanical analysis. The detector and the classifier have complementary roles. The detector is deliberately permissive, favouring sensitivity over precision, and proposes every cell-like object in the frame, including out-of-focus cells, echinocytes, stomatocytes, overlapping cells and debris. On the 159 validation images of its training dataset (11,833 annotated cells), it reached a precision of 0.95, a recall of 0.94 and a mean average precision of 0.98 at an intersection-over-union threshold of 0.5. The classifier then applies the morphological criterion that matters for flicker spectroscopy: an isolated, normocytic discocyte with a sufficiently symmetric and sharply defined equatorial contour.

\subsection*{Classifier training and evaluation}

The annotated dataset comprised 6,746 regions of interest, 2,110 labelled as eligible by an expert (C.V.-G.) on the first frame of each video and 4,636 not marked as eligible. Each region of interest is a square of side $2D_{\mathrm{RBC}}$ (approximately $256\times256$ pixels) centred on the detected centroid, with reflection padding near image boundaries. The final fully connected layer of an ImageNet-initialized ResNet18 was replaced by a fully connected layer with two outputs, all layers were fine-tuned, and the cross-entropy loss was weighted by inverse class frequencies to compensate for the class imbalance. The classifier was trained on this dataset, with a fraction of the regions held out for model selection. Regions of interest were resized to $224\times224$ pixels, and training used the Adam optimizer (learning rate $10^{-4}$, divided by 10 after three epochs without improvement of the validation loss; batch size 32) for 20 epochs, with random flips, rotations and changes of brightness and contrast of up to 10\%. The weights with the highest validation accuracy were retained.

\subsection*{Choice of the production threshold}

\begin{figure}[htpb]
\centering
\includegraphics[width=\linewidth]{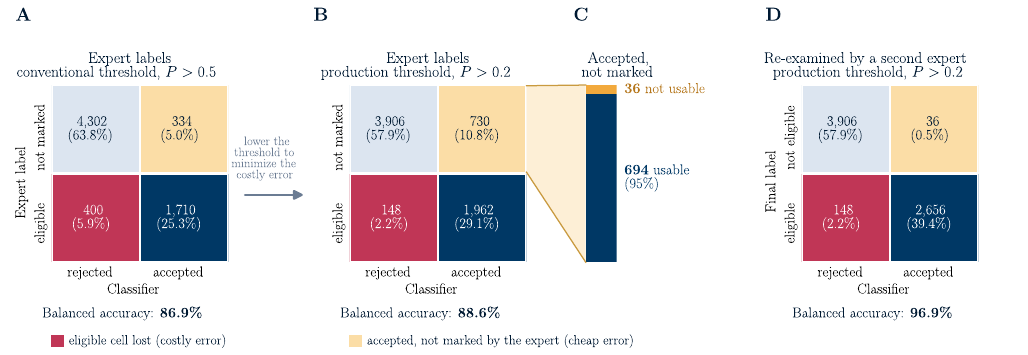}
\caption{\textbf{Choice of the production threshold of the eligibility classifier.} Agreement between the classifier and the expert labels over the 6,746 regions of interest of the annotated dataset. (\textbf{A})~Conventional threshold. (\textbf{B})~Production threshold. (\textbf{C})~Re-examination by a second expert, with the kymographs and snapshots of the tracked contour, of the 730 accepted candidates that the expert had not marked. (\textbf{D})~Production threshold, counting the usable candidates as eligible; the rejected candidates were not re-examined. Percentages refer to the 6,746 regions; the balanced accuracy is the mean of sensitivity and specificity.}
\label{fig:threshold}
\end{figure}

The classifier was evaluated by its agreement with the expert labels over the annotated dataset, each region of interest being scored as in production (Fig.~\ref{fig:threshold}). At the conventional threshold $P=0.5$, it rejects 400 of the 2,110 eligible cells. This is the costly error: the cell is lost, and a non-random loss would bias the analysed population. Accepting a candidate that the expert had not marked is a cheaper error, because the candidate remains subject to the contour-level diagnostics of later stages (Section~\ref{sec:helfrich}). The production threshold was therefore lowered to $P=0.2$, which leaves 148 eligible cells lost and 730 accepted candidates not marked by the expert. The expert labels were assigned from the first frame alone and are conservative: re-examined by a second expert (J.B.G.) with the kymographs and 20 snapshots of the tracked contour, 694 of these 730 candidates (95\%) were usable for flicker analysis. The candidates rejected by the classifier were not re-examined. Table~\ref{tab:heldout} gives the agreement separately for the regions used to fit the weights of the classifier and for the 616 regions that were not.

\begin{table}[hbt!]
\caption{Agreement between the eligibility classifier and the expert labels, for the regions of interest used to fit the weights of the classifier and for those that were not. Each region was scored as in production.}
\label{tab:heldout}
\centering\small\setlength{\tabcolsep}{4pt}
\begin{tabular}{lrcccccc}
\hline
 & & \multicolumn{3}{c}{$P>0.5$} & \multicolumn{3}{c}{$P>0.2$} \\
Regions of interest & $n$ & Accuracy & Sensitivity & Specificity & Accuracy & Sensitivity & Specificity \\
\hline
All & 6,746 & 89.1\% & 81.0\% & 92.8\% & 87.0\% & 93.0\% & 84.3\% \\
Used to fit the weights & 6,130 & 89.5\% & 81.4\% & 93.1\% & 87.1\% & 93.2\% & 84.4\% \\
Not used to fit the weights & 616 & 85.6\% & 77.7\% & 89.6\% & 85.7\% & 91.5\% & 82.7\% \\
\hline
\end{tabular}
\end{table}

\subsection*{Eligibility yield}

\begin{figure}[H]
\centering
\includegraphics[width=0.5\linewidth]{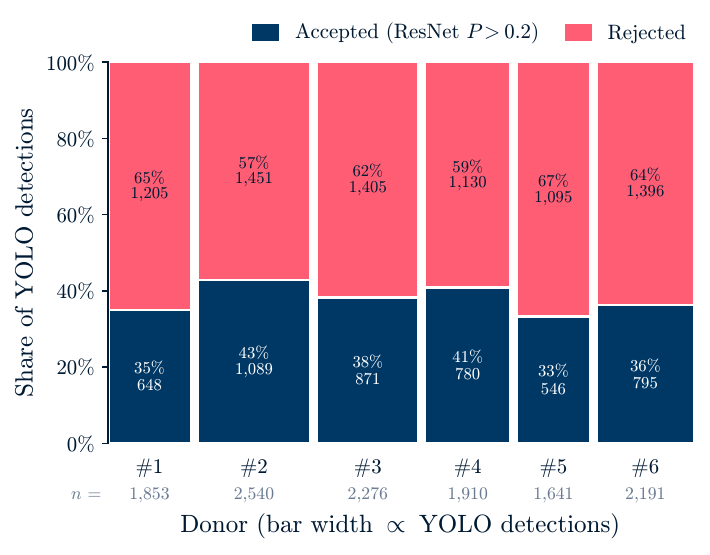}
\caption{\textbf{Detection and eligibility yield in the quercetin experiment.} Candidate cells were localized by YOLO on the first frame of each video and classified by the ResNet18 eligibility classifier; accepted candidates entered contour analysis. Of 12,411 YOLO detections, 4,729 (38\%) were accepted. Bar height is normalized to the detections of each donor, and bar width is proportional to their number ($n$, below each donor); accepted (blue) and rejected (pink) fractions are given as percentages and absolute counts. Control and quercetin-treated cells are pooled.}
\label{fig:funnel}
\end{figure}

\begin{figure}[H]
\centering
\includegraphics[width=0.83\linewidth]{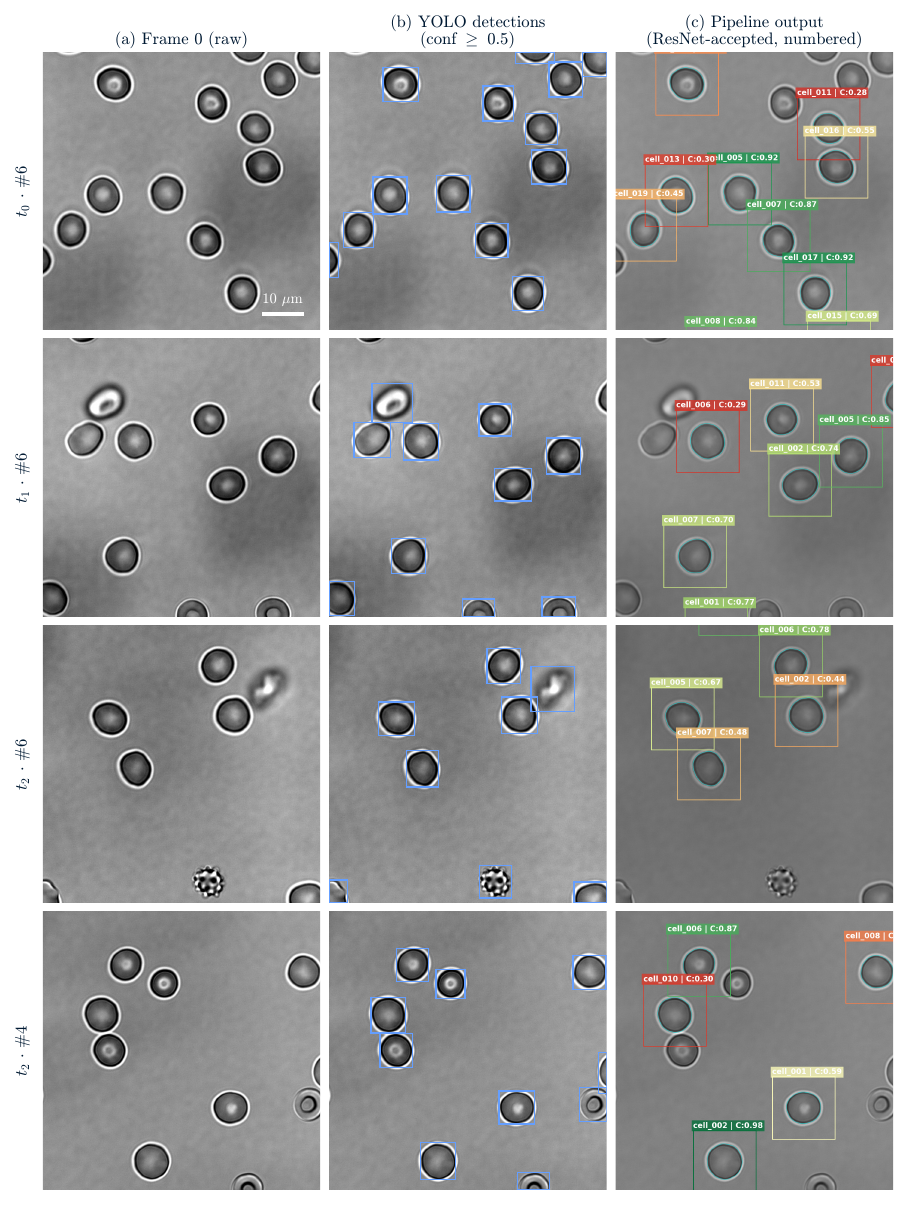}
\caption{\textbf{Cell detection on the first frame, from raw image to analysed cells.} Each row is a $1024\times1024$-pixel crop (a quarter of the field of view) of the first frame of one video. (\textbf{a})~Raw frame, contrast-stretched to the 0.5--99.5 percentiles of the crop. (\textbf{b})~Candidate cells localized by YOLO (confidence $\geq0.5$; 41 boxes in the four crops). (\textbf{c})~Output image of the pipeline: candidates accepted by the eligibility classifier (22 cells with their centre in the crops), numbered and coloured from red to green by classifier confidence. This image is normalized over the whole field of view, so its grey levels differ slightly from (a). Scale bar, 10~$\mu$m.}
\label{fig:examples}
\end{figure}

Figure~\ref{fig:funnel} shows, for each donor, the fraction and number of YOLO detections accepted or rejected by the classifier in the quercetin experiment. Of 12,411 detections, 4,729 (38\%) were accepted. Figure~\ref{fig:examples} illustrates both stages on four fields of view.

\section{GPU-batched tracking and computational benchmark}
\label{sec:gpu}

For every frame, the image of the field of view is broadcast to the polar sampling grids of the $N$ accepted cells (main text, Fig.~2). The polar maps form a tensor of shape $(N,1,N_r,N_\theta)$, with $N_\theta=1024$ angular and $N_r$ radial samples over a 50-pixel annulus around the expected membrane position. Bicubic interpolation with reflection padding, radial Gaussian smoothing (width 2 pixels), central-difference differentiation along $r$, angular Gaussian smoothing ($\sigma_\theta=0.026$~rad), selection of the innermost positive gradient peak above 30\% of the maximum, and parabolic sub-pixel refinement are executed as tensor operations on this array in a single GPU pass (PyTorch). The outputs, the absolute contour radii $(N,N_\theta)$ and the updated centroids $(N,2)$, are transferred to the host and accumulated into arrays of shape $(N,T,N_\theta)$ and $(N,T,2)$. The updated centroids define the polar grids of the next frame. Rotational correction, by circular cross-correlation with an adaptive reference in Fourier space (increment limited to $\pm2$ angular bins, exponential update weight 0.05), is likewise applied to all cells at once.

The benchmark of the main text (Table~2) was measured on an NVIDIA GeForce RTX 4060 Laptop GPU with 300-frame recordings at $N_\theta=1024$, averaged over eight representative videos. It includes polar resampling, membrane localization, sub-pixel refinement, centroid re-centring and rotational correction. It does not include video loading, YOLO detection, ResNet classification, Helfrich fitting or the computation of fluctuation observables, which were not timed jointly. The benchmark covers one to seven accepted cells per field; denser fields and the memory limit of the GPU were not evaluated.
The benchmark used PyTorch 2.12.0 with CUDA 13.0. The computation of the fluctuation observables, which runs on the CPU cell by cell, was timed separately on the same computer (Intel Core i9-12900H, 20 threads): $7.1\pm0.2$~s per cell (mean $\pm$ SD over eight cells) for a 1000-frame recording at $N_\theta=1024$, with a cost that grows linearly with the number of frames. This stage, and not contour tracking, therefore limits the throughput, to about 500 cells per hour on one computer. Video loading, YOLO detection, ResNet classification and the Helfrich fit were not timed. The dataset of this work was processed on a different computer (NVIDIA GeForce RTX 3060, Intel Core i7-12700F; PyTorch 2.6.0 with CUDA 12.4), for which no timings were recorded.

\section{Contour-localization precision}
\label{sec:loc}

\begin{figure}[H]
\centering
\includegraphics[width=\linewidth]{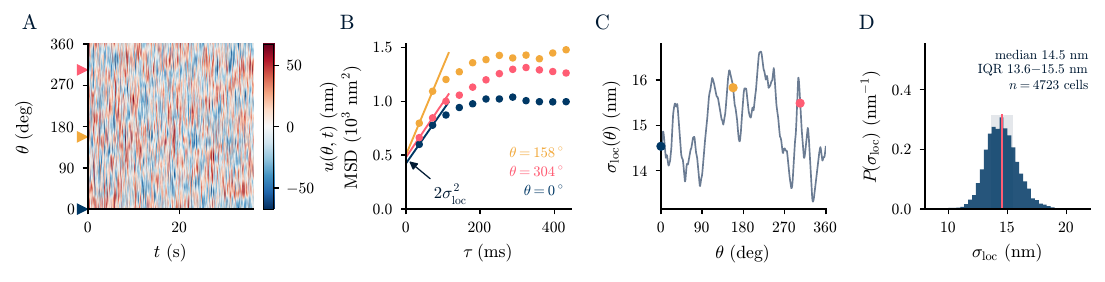}
\caption{\textbf{Contour-localization precision from the zero-lag intercept of the MSD.} (\textbf{A})~Corrected fluctuation map $u(\theta,t)$ of a representative control erythrocyte; arrowheads mark the three angular positions analysed in (B). (\textbf{B})~Transverse MSD at those positions (symbols) and straight line through the first two lags, extrapolated to $\tau=0$; the intercept is $2\sigma_{\mathrm{loc}}^{2}$ (Eq.~\ref{eq:msd_intercept}). (\textbf{C})~$\sigma_{\mathrm{loc}}(\theta)$ along the contour of the same cell; circles, the positions shown in (B). (\textbf{D})~Distribution of the per-cell $\sigma_{\mathrm{loc}}$ (median over $\theta$) for the cells of the quercetin experiment, $n=4{,}723$ (1,432 control and 3,291 quercetin-treated cells, six donors); line, median (14.5~nm); shaded band, interquartile range (13.6--15.5~nm). The axis spans 8--22~nm; 110 cells (2.3\%) fall outside it and are included in the statistics.}
\label{fig:loc}
\end{figure}

The localization precision of the contour, $\sigma_{\mathrm{loc}}$, was estimated from the short-lag behaviour of the transverse mean-square displacement (MSD) of the corrected fluctuation field $u(\theta,t)$, evaluated separately at each of the 1024 angular positions of every cell. An uncorrelated localization error of variance $\sigma_{\mathrm{loc}}^{2}$ adds a lag-independent offset to the MSD of a one-dimensional trajectory, so that at short lags
\begin{equation}
\mathrm{MSD}(\theta,\tau)\simeq 2\,\sigma_{\mathrm{loc}}^{2}(\theta)+2\,D_{\mathrm{eff}}(\theta)\,\tau .
\label{eq:msd_intercept}
\end{equation}
The straight line through the first two lags, $\tau=\Delta t$ and $\tau=2\Delta t$ ($\Delta t=36$~ms), was extrapolated to $\tau=0$, which gives $2\,\sigma_{\mathrm{loc}}^{2}(\theta)=2\,\mathrm{MSD}(\theta,\Delta t)-\mathrm{MSD}(\theta,2\Delta t)$ (Fig.~\ref{fig:loc}A--C). Angular positions with a non-positive intercept (0.02\% of $4.8\times10^{6}$ trajectories) were discarded, and each cell was assigned the median of $\sigma_{\mathrm{loc}}(\theta)$ over its contour.

Over the 4,723 cells of the quercetin experiment (1,432 control and 3,291 quercetin-treated cells; six further cells with $D_{\mathrm{eff}}>0.05~\mu$m$^{2}$\,s$^{-1}$, a signature of failed contour tracking, were excluded), the median was $\sigma_{\mathrm{loc}}=14.5$~nm (interquartile range 13.6--15.5~nm; 95\% confidence interval of the median 14.3--14.7~nm, bootstrap over donors), that is, 0.22 pixels (Fig.~\ref{fig:loc}D). Because membrane motion that decorrelates within one frame interval also contributes to the intercept, this value is an upper bound of the localization error.

\section{Confined Helfrich model and estimation of effective parameters}
\label{sec:helfrich}

\subsection*{Scope}

This section describes the estimation of the effective bending rigidity ($\kappa$), tension ($\sigma$) and confinement ($\gamma$) from the static angular fluctuation spectrum of each accepted RBC. The three quantities are obtained by a single least-squares fit of a model of the measured spectrum, which accounts for the projection of the membrane modes onto the equatorial contour, for the camera exposure and for the angular smoothing applied during contour detection. They depend on the assumed mean viscosity and must be interpreted as effective parameters within the confined Helfrich description, not as direct and independent measurements of intrinsic material constants.

\subsection*{Spectral representation}

For each cell, the corrected contour radius $r(\theta,t)$ was expressed relative to its temporal mean, $u(\theta,t)=r(\theta,t)-\bar r(\theta)$, after conversion to physical units. The complex angular Fourier amplitudes and the static spectrum were
\begin{equation}
u_n(t)=\frac{1}{N_\theta}\sum_{j=0}^{N_\theta-1}u(\theta_j,t)\,e^{-in\theta_j},
\qquad
P(n)=\left\langle|u_n(t)|^2\right\rangle_t,
\label{eq:spectrum}
\end{equation}
with $N_\theta=1024$. No angular window was applied because the contour is periodic. The area-equivalent radius of the cell was calculated from the contour area of each frame, $A(t)$, obtained with the shoelace formula, and averaged over time, $R=\langle\sqrt{A(t)/\pi}\rangle_t$. The wavenumber associated with mode $n$ is $q_n=n/R$.

\subsection*{Model of the measured spectrum}

In the confined Helfrich description, a planar membrane mode of wavenumber $k$ has energy density $E(k)=\kappa k^4+\sigma k^2+\gamma$ \cite{Helfrich1973,Gov2003} and, being overdamped, relaxes with time $\tau(k)=4\bar\eta k/E(k)$, with $\bar\eta=(\eta_{\mathrm{in}}+\eta_{\mathrm{out}})/2$. Only the contour in the focal plane is observed, so the amplitude of contour mode $n$ is the sum of all planar modes with wavevector component $q_n$ along the contour and any component $q_y$ normal to it; modes with $\pm q_y$ contribute equally because $E$ depends only on $k$. Summing their independent variances, $k_{\mathrm{B}}T/[A\,E(k)]$, and converting the sum over $q_y$ into an integral gives the projected spectrum \cite{Pecreaux2004}. Two instrumental filters act on it. Each frame integrates the contour over the exposure time $\tau_e$, which retains the fraction
\begin{equation}
f(x)=\frac{2\left(x-1+e^{-x}\right)}{x^{2}},\qquad x=\frac{\tau_e}{\tau(k)},
\label{eq:exposure}
\end{equation}
of the variance of a mode. This factor follows from averaging the exponential correlation $e^{-|t-t'|/\tau(k)}$ of an overdamped mode over the exposure window, $f=\tau_e^{-2}\int_0^{\tau_e}\!\int_0^{\tau_e}e^{-|t-t'|/\tau(k)}\,dt\,dt'$ (Ref.~\cite{Pecreaux2004}, Appendix~B). In addition, contour detection smooths the radial-gradient map along $\theta$ with a Gaussian of width $\sigma_\theta$, which multiplies the power of mode $n$ by $G(n)=\exp[-(n\sigma_\theta)^2]$. The resulting model of the measured spectrum is
\begin{equation}
P_{\mathrm{mod}}(n)=G(n)\,\frac{k_{\mathrm{B}}T}{\pi L}\int_0^{\infty}\frac{f\!\left(\tau_e/\tau(k)\right)}{\kappa k^4+\sigma k^2+\gamma}\,dq_y,
\qquad k=\sqrt{q_n^2+q_y^2},
\label{eq:model}
\end{equation}
with $L=2\pi R$ the contour length (main text, Eq.~5). The exposure factor enters inside the integral because each planar mode contributing to $n$ has its own $k$ and $\tau(k)$. Slow modes ($\tau(k)\gg\tau_e$), frozen within a frame, are unaffected ($f\to1$), whereas fast modes ($\tau(k)\ll\tau_e$) are averaged out ($f\simeq2\tau(k)/\tau_e$). Because $\tau(k)\simeq4\bar\eta/(\kappa k^3)$ at large $k$, the correction attenuates mainly the high modes.

\subsection*{Ideal limit and spectral slopes}

For $\tau_e\to0$, $\sigma_\theta=0$ and $\gamma=0$, Eq.~\ref{eq:model} reduces to the equatorial spectrum of Yoon \emph{et al.} \cite{yoon2009},
\begin{equation}
P(n)=\frac{k_{\mathrm{B}}T}{2\sigma L}\left[\frac{1}{q_n}-\frac{1}{\sqrt{q_n^2+\sigma/\kappa}}\right],
\label{eq:yoon}
\end{equation}
which scales as $q_n^{-1}$ where tension dominates and as $q_n^{-3}$ where bending dominates, with a crossover at $n\simeq R\sqrt{\sigma/\kappa}$; confinement flattens the lowest modes below $n\simeq R\sqrt{\gamma/\sigma}$. These are the slopes of the projected contour spectrum, one unit shallower than the $k^{-2}$ and $k^{-4}$ laws of a planar membrane, because each contour mode integrates over the wavevector component normal to the contour. They are the guides drawn in Fig.~4E of the main text. The measured spectrum decays faster than these ideal laws at high modes, because the exposure factor and the angular smoothing progressively remove power from the shortest wavelengths. This steepening is instrumental and is accounted for by Eq.~\ref{eq:model}; it must not be read as a bending-dominated $q^{-4}$ regime. Its importance is illustrated by one cell of the dataset, for which fitting the projected spectrum without the two instrumental corrections gave $\kappa=247\,k_{\mathrm{B}}T$ instead of $33\,k_{\mathrm{B}}T$, with $\sigma$ at a fit bound: without the instrumental corrections, the attenuation of the high modes is attributed to a stiffer membrane.

\subsection*{Numerical evaluation and fixed constants}

With the exposure factor included, the integral of Eq.~\ref{eq:model} has no closed form. In the fit, it was evaluated numerically by 96-point Gauss--Legendre quadrature after the substitution $q_y=q_n\tan\vartheta$, $\vartheta\in[0,\pi/2)$. The fixed constants were $T=310$~K; $\tau_e=10$~ms, the exposure time recorded in the acquisition metadata; $\bar\eta=6$~mPa\,s \cite{Rodriguez-Garcia2015-ul,yoon2009}; and $\sigma_\theta=2N\Delta x/D=0.026$~rad, set by the contour-detection smoothing ($N=1.5$, pixel size $\Delta x=0.065~\mu$m, nominal RBC diameter $D=7.5~\mu$m) and identical for all cells. The frame interval (36~ms) does not enter the static model.

\subsection*{Joint parameter estimation}

The three parameters were fitted simultaneously over modes $n=2$--20. For each cell, the unweighted sum of squared residuals
\begin{equation}
r_n=\ln P_{\mathrm{mod}}(n;\kappa,\sigma,\gamma)-\ln P(n),\qquad n=2,\dots,20,
\label{eq:residual}
\end{equation}
was minimized with respect to $(\ln\kappa,\ln\sigma,\ln\gamma)$ by a bounded trust-region least-squares algorithm (SciPy \texttt{least\_squares}), within the bounds of Table~\ref{tab:fit}. The fit was started from the two starting points of the table, which differ only in $\gamma$, and the solution with the lower final cost was kept. Cells whose spectrum was non-positive or non-finite in any fitted mode were not fitted. Logarithmic residuals give each mode equal weight across the several decades spanned by the spectrum, and fitting the logarithms of the parameters keeps them positive and on comparable scales. Parameters are reported as $\kappa$ in units of $k_{\mathrm{B}}T$ ($T=310$~K), $\sigma$ in $\mu$N/m and $\gamma$ in J/m$^4$. Although the three parameters are fitted together, each is constrained mainly by a different part of the spectrum: confinement by the lowest modes, tension by the intermediate modes and bending by the highest modes.

\begin{figure}[H]
\centering
\includegraphics[width=\linewidth]{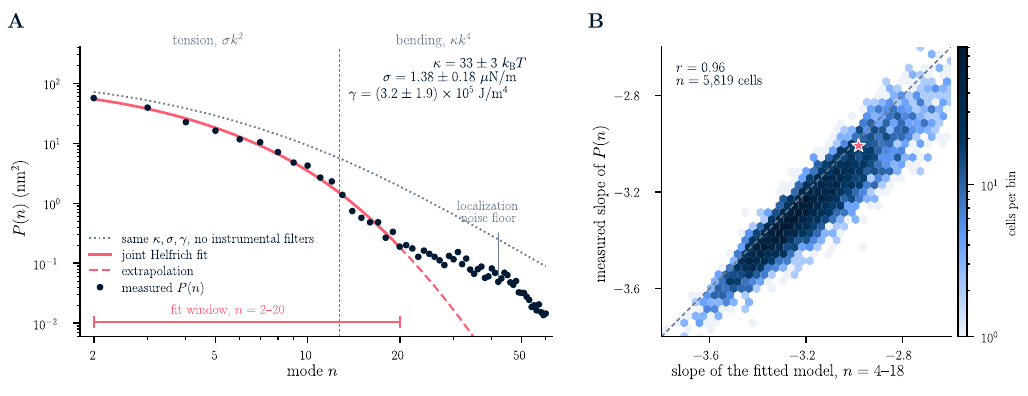}
\caption{\textbf{Joint fit of the confined Helfrich model.} (\textbf{A})~Static angular spectrum $P(n)$ of one quercetin-treated erythrocyte (dots) and joint fit of Eq.~\ref{eq:model} over $n=2$--20 (solid line; the bracket marks the fit window), with its extrapolation to higher modes (dashed line). Dotted line, model with the same $\kappa$, $\sigma$ and $\gamma$ and without the exposure and angular-smoothing factors. The vertical line marks the mode at which $\kappa k^4=\sigma k^2$, $n=R\sqrt{\sigma/\kappa}\simeq13$. The uncertainties of the parameters are the standard errors of the fit. Above $n\approx20$ the measured spectrum approaches the localization noise floor. (\textbf{B})~Log--log slope of the measured $P(n)$ over $n=4$--18 against the slope of the fitted model over the same modes, for the 5,819 cells with no parameter at a fit bound (hexagonal bins, logarithmic colour scale; dashed line, identity; star, the cell of panel~A; Pearson $r=0.96$). The axes span $-3.8$ to $-2.6$; 233 cells (4.0\%) fall outside and are included in $r$.}
\label{fig:helfrichfit}
\end{figure}

Figure~\ref{fig:helfrichfit}A shows the fit of one cell of the dataset. The model follows the measured spectrum over the fitted modes; beyond $n=20$ the measured spectrum flattens onto the localization noise floor and departs from the extrapolated model. With the same $\kappa$, $\sigma$ and $\gamma$ but without the two instrumental filters ($\tau_e=0$, $\sigma_\theta=0$), the model lies above the fitted one by a factor that grows from 1.3 at $n=2$ to 10 at $n=20$: this is the power removed by the exposure and by the angular smoothing. As a consistency check over the population, the log--log slope of the measured spectrum over $n=4$--18 was compared, cell by cell, with the slope of the fitted model over the same modes (Fig.~\ref{fig:helfrichfit}B). For the 5,819 cells with a fit and no parameter at a bound, the two slopes were strongly correlated (Pearson $r=0.96$; median slope $-3.27$ measured and $-3.20$ for the model), whereas the same parameters without the instrumental filters give a median slope of $-2.00$. Because the slope is computed from the spectrum that was fitted, this agreement shows that the three-parameter model reproduces the shape of the spectrum of each cell; it is not an independent validation.

\begin{table}[hbt!]
\caption{Settings of the joint fit of the effective confined Helfrich parameters.}
\label{tab:fit}
\centering
\begin{tabular}{l c l l}
\hline
Parameter & Modes & Bounds & Starting values \\
\hline
Confinement, $\gamma$ & 2--20 & $[10^{-5},10^{3}]$~pN\,$\mu$m$^{-3}$ ($10$--$10^{9}$~J/m$^4$) & 0.01 and 0.3~pN\,$\mu$m$^{-3}$ \\
Tension, $\sigma$ & 2--20 & $[10^{-5},10^{3}]~\mu$N/m & 0.8~$\mu$N/m \\
Bending rigidity, $\kappa$ & 2--20 & $[10^{-3},10^{2}]$~pN\,$\mu$m ($0.23$--$2.3\times10^{4}\,k_{\mathrm{B}}T$) & 0.15~pN\,$\mu$m ($35\,k_{\mathrm{B}}T$) \\
\hline
\end{tabular}
\end{table}

\subsection*{Mode selection and quality control}

Table~\ref{tab:modes} summarizes the treatment of the angular modes. Mode $n=0$ is removed by mean subtraction, and mode $n=1$ is excluded because it is particularly sensitive to residual translation. All analyses use modes $n=2$--20; modes $n\geq21$ approach the localization noise floor under the present acquisition conditions and are not used. The attenuation of the highest fitted modes by the angular smoothing is included in the model rather than handled by truncating the mode range.

\begin{table}[hbt!]
\caption{Treatment of angular modes in the mechanical analysis.}
\label{tab:modes}
\centering
\begin{tabular}{c l}
\hline
Modes & Treatment and rationale \\
\hline
$n=0$ & Excluded; angular mean radius, removed by mean subtraction. \\
$n=1$ & Excluded; sensitive to residual translational motion. \\
$n=2$--20 & Joint fit of $\kappa$, $\sigma$ and $\gamma$; mode dynamics. \\
$n\geq21$ & Not used. \\
\hline
\end{tabular}
\end{table}

Upstream quality control comprised the morphological eligibility gate, contour continuity assessment and motion correction. The implementation also computes a \emph{verticality score} from the corrected kymograph, based on the anisotropy of its Sobel gradients,
\begin{equation}
V=\frac{\sum|\partial r/\partial t|}{\sum|\partial r/\partial\theta|+\varepsilon},
\label{eq:verticality}
\end{equation}
for which lower values indicate a more vertically aligned, and therefore more consistently rotation-corrected, kymograph. For every cell, the implementation stores the classifier confidence, the execution status of each metric, the standard errors of $\kappa$, $\sigma$ and $\gamma$, a flag for parameters at a fit bound, and a goodness-of-fit statistic, the root-mean-square of $r_n$ (Eq.~\ref{eq:residual}).

\subsection*{Uncertainty and fit-bound estimates}

The standard errors of $\kappa$, $\sigma$ and $\gamma$ were obtained from the fit. The covariance of the log-parameters was estimated as $s^2(J^{\top}J)^{-1}$, with $J$ the Jacobian of the residuals at the solution and $s^2=\sum_n r_n^2/(19-3)$, and each standard error is the parameter value times the square root of the corresponding diagonal element (delta method). A parameter within 0.01 log-units of a bound was flagged, kept at the bound value and given no standard error. These standard errors describe the uncertainty of the fit to a given spectrum; they do not include the statistical uncertainty of the spectrum itself, which is estimated from a finite record, and should therefore be regarded as lower bounds of the total uncertainty.

Of the 7,553 cells processed by the pipeline, $\gamma$ reached its lower bound in 1,638 cells (21.7\%), $\kappa$ in 110 (1.5\%) and $\sigma$ in 26 (0.3\%). For these cells the flagged value is a bound, not an estimate; a $\gamma$ at its lower bound indicates that the lowest modes show no confinement resolvable by the fit. Median values over all cells were $\kappa=35.2\,k_{\mathrm{B}}T$ (interquartile range 28.3--39.9), $\sigma=1.13~\mu$N/m and $\gamma=2.0\times10^{5}$~J/m$^4$ ($2.8\times10^{5}$~J/m$^4$ excluding cells with $\gamma$ at its bound). In the population comparisons of the main text, cells with a parameter at a bound are excluded from the analysis of that parameter.

\subsection*{Interpretation}

The effective parameters should be interpreted jointly. Because $\kappa$, $\sigma$ and $\gamma$ are fitted together to the same 19 modes, their estimates are correlated, and part of the covariation observed between them across cells may reflect this correlation. Their values depend on the imaging configuration, the selected mode range, the contour-localization precision ($\sigma_{\mathrm{loc}}\approx14.5$~nm; Section~\ref{sec:loc}), the cell geometry, the assumed mean viscosity $\bar\eta$, which enters through the exposure correction, and the assumptions of the confined Helfrich model. Accordingly, the method is best suited to compare effective mechanical states across cells and controlled experimental conditions acquired under a standardized protocol.

\section{Dynamical descriptors}
\label{sec:dyn}

\paragraph{Amplitude.} The local fluctuation amplitude is the temporal standard deviation $s_h(\theta)=\langle u(\theta,t)^2\rangle_t^{1/2}$; the cell-level value is its angular mean.

\paragraph{MSD.} The transverse MSD (main text, Eq.~2) was computed for lags up to $T/4$. The short-lag effective diffusion coefficient $D_{\mathrm{eff}}$ and the anomalous exponent $\alpha_{\mathrm{anom}}$ were obtained over the first 10 lags ($\tau\le0.36$~s), the latter as the slope of $\log\mathrm{MSD}$ versus $\log\tau$. Both are descriptive parameters of contour dynamics.

\paragraph{Spectral entropy.} The temporal power spectral density $S(\theta,f)$ was estimated at each angular position with Welch periodograms and Hann windows. After removal of the zero-frequency component, the normalized distribution $p_f(\theta)$ was used to compute the relative spectral entropy (main text, Eq.~3), normalized by the logarithm of the number of non-zero frequency bins, so that $0\le H_{\mathrm{rel}}\le1$.

\paragraph{Mode relaxation.} For modes $n=2$--20, the normalized autocorrelation $C_n(\tau)$ (main text, Eq.~7) was used to define the half-decorrelation time $\tau_{n,1/2}$, the first lag at which $C_n$ falls below 0.5 (linear interpolation between frames), and the relaxation rate $\Gamma(n)=\ln2/\tau_{n,1/2}$. Modes for which $C_n$ is already below 0.5 at the first lag relax faster than the frame interval and are temporally unresolved; with a frame interval of 36~ms, resolved rates satisfy $\Gamma\le\ln2/\Delta t\approx19$~s$^{-1}$.

\end{document}